\documentclass[12pt,a4paper]{article}
\usepackage[T1]{fontenc}
\usepackage[utf8]{inputenc}
\usepackage{CJKutf8}
\usepackage{amsmath,amssymb,graphicx,booktabs,tabularx,makecell}
\usepackage{xcolor,tikz}
\usetikzlibrary{patterns}
\usepackage{cite,xurl,microtype,needspace}
\usepackage[section]{placeins}
\usepackage[a4paper,margin=25mm,headheight=15pt]{geometry}
\usepackage[font=small,labelfont=bf]{caption}
\DeclareCaptionType{diagram}[Diagram][List of diagrams]
\usepackage{fancyhdr}
\usepackage[hidelinks]{hyperref}
\hypersetup{pdftitle={Coupling identifiability in cosmological collider physics: Tree protection and loop lifting},pdfauthor={Dong Zhang}}
\renewcommand{\headrulewidth}{0.4pt}
\newcommand{\keywords}[1]{\par\smallskip\noindent\textbf{Keywords:} #1\par}
\renewenvironment{abstract}{\par\medskip\noindent\textbf{Abstract}\par\smallskip}{\par\medskip}
\begin{document}
\fancypagestyle{preprintfirst}{%
  \fancyhf{}%
  \fancyhead[L]{\small\itshape Submitted to Chinese Physics C}%
  \fancyfoot[C]{\thepage}%
  \renewcommand{\headrulewidth}{0pt}}
\thispagestyle{preprintfirst}
{\Large\bfseries\raggedright Coupling identifiability in cosmological collider physics: Tree protection and loop lifting\par}
\begingroup
\par\vspace{4mm}
\noindent Dong Zhang (\begin{CJK*}{UTF8}{gbsn}张东\end{CJK*})
\par\smallskip
\noindent{\small Department of Physics, School of Science, Tianjin University, Tianjin 300350, China}
\par\noindent{\small\href{mailto:yanyandreamer@tju.edu.cn}{yanyandreamer@tju.edu.cn}}
\endgroup
\begin{abstract}
Primordial correlations can reveal heavy-particle masses during inflation, but reconstructing their interactions also requires separating coupling changes from mass shifts. We identify a structural limitation of this reconstruction in a model with two heavy scalar fields. When the light--heavy mixing vector is an eigenvector of the heavy coupling matrix, mass refitting hides a particular coupling displacement through second order in the frequency separation. With both masses and two local contact backgrounds free, the weakest bispectrum response is cubic, compared with quadratic at generic couplings. Eliminating the heavy fields shows that the same compensation persists in every fixed pure-light tree correlator of the model. A closed heavy triangle directly probes the heavy combination unsourced by the light field. At a specified aligned baseline, it restores a quadratic minimum after the common fit. This power persists when the other terms of the weak coupling expansion are included at sufficiently small coupling. Three numerical tests support the hierarchy and its misalignment transition; the loop result remains stable to the first correction to the leading nonanalytic signal in the squeezed limit. The result explains why extending tree-level measurements can leave an interaction ambiguity that a quantum loop resolves at a lower order.
\end{abstract}
\section{Introduction}\label{m:sec:1}

Primordial correlations offer a way to reconstruct the particles and interactions present during inflation. Heavy fields imprint nonanalytic momentum dependence whose frequencies and angular structure encode their masses and spins \cite{ref19,ref11,ref12,ref13}. Quasi-single-field inflation provides a concrete transfer mechanism \cite{ref10,ref20}, with effective-field-theory extensions and Hubble-scale realizations \cite{ref14,ref21}. Standard-clock oscillations, flavor interference and signal phases supply further information \cite{ref23,ref24,ref25}. Reconstructing interactions requires deciding which coupling changes remain distinguishable when the particle masses and smooth light-field contributions are fitted simultaneously.

Nearby heavy species make this question particularly acute. Coupling changes redistribute exchange weights, while mass shifts alter frequencies and phases; these shape variations can compensate one another. Full rank at a nonzero mass separation can therefore coexist with an arbitrarily weak response to a particular interaction change. Super-resolution theory distinguishes exact recovery from stable recovery near coincidence \cite{ref50,ref6}, and cubic singular-value laws are known for two-node confluent Vandermonde systems \cite{ref5}. Here the physical question is which interaction Hamiltonians select such a compensation and whether additional primordial correlators remove it.

Existing calculations provide several ways to distinguish exchange channels. Full multiple- and double-exchange templates are available \cite{ref16,ref1}, including proposals to use phases, flavor oscillations and the trispectrum for channel discrimination. Loop interference probes nearly degenerate mass spectra \cite{ref9}. Analytic triangle signals \cite{ref56} and numerical loop templates \cite{ref58} extend this information beyond tree level. Observational searches also fit full shapes together with smooth contributions in cosmic microwave background (CMB) and galaxy data \cite{ref44,ref45,ref3,ref2,ref4,ref46,ref51}. These advances motivate asking whether additional channel information determines every interaction combination after a common mass fit.

We study a model with two heavy scalar fields and fit both masses and two independent contact amplitudes. Alignment of the mixing vector with an eigenvector of the heavy coupling matrix selects a coupling displacement compensated by mass shifts. The weakest bispectrum response is then cubic in the small frequency separation, rather than generically quadratic. In the heavy basis selected by the mixing, the orthogonal field has no linear light-field source. A tree reaches this field through two mass-mixing insertions, which protect the same compensation in every fixed pure-light tree correlator.

A closed heavy loop accesses the unsourced field directly. At a specified aligned baseline, a heavy triangle changes the weakest response to quadratic order after both masses and contacts are refitted in the summed signal. The distinction is consequential: extending tree measurements preserves this common cubic upper bound, whereas the selected quantum contribution changes the order. Sections~\ref{m:sec:2}--\ref{m:sec:5} define the reconstruction problem and establish the mechanism. Section~\ref{m:sec:6} gives three numerical tests, and Section~\ref{m:sec:7} discusses their inference implications. Appendices A--G contain the proofs and numerical conventions.

\section{Model and reconstruction problem}\label{m:sec:2}

\subsection{Hamiltonian and amplitude coordinates}\label{m:sec:2.1}

Consider exact de Sitter space, Bunch--Davies (BD) initial conditions, one canonical massless scalar \(\phi\), and two canonical massive scalars \(\sigma_i\), all with unit free sound speed. Set the Hubble scale to one and write

\begin{equation}
M_i^2=9/4+\mu_i^2,\qquad \mu_i>0.
\label{m:eq:1}
\end{equation}

The retained interaction Hamiltonian is

\begin{equation}
\begin{split}
H_{\rm int}=\int d^3x\,a^3\biggl[&-\sum_i\rho_i\sigma_i\dot\phi-\sum_{ij}\ell_{ij}\sigma_i\sigma_j\dot\phi\\
&-\sum_i\frac{\rho_i\sigma_i}{2F_{\rm EFT}}\left(\dot\phi^2-\frac{(\nabla\phi)^2}{a^2}\right)\biggr].
\end{split}
\label{m:eq:2}
\end{equation}

The scale \(F_{\rm EFT}\) sets the strength of the last term in the effective field theory. Here \(\ell\) is real symmetric, and \(\sum_{ij}\) runs over the full matrix, including both off-diagonal entries. Retain one quadratic mixing for single exchange and two for double exchange. The velocities in \eqref{m:eq:2} are free interaction-picture velocities. These specifications fix the cross-species multiplicity and the relative time- and space-derivative vertices.

The linear mixing selects a direction in the two-dimensional heavy-field space. Let \(n=\rho/\|\rho\|\) and \(n_\perp=(-n_2,n_1)^T\). We call the sourced combination bright and its orthogonal partner dark:
{
\[
\begin{pmatrix}\sigma_{\rm b}\\ \sigma_{\rm d}\end{pmatrix}
=\begin{pmatrix}n_1&n_2\\-n_2&n_1\end{pmatrix}
\begin{pmatrix}\sigma_1\\\sigma_2\end{pmatrix},
\qquad H_{\rm mix}=-\int d^3x\,a^3\|\rho\|\sigma_{\rm b}\dot\phi .
\]}
At alignment, \(\ell n=\ell_{\rm b}n\) and \(\ell n_\perp=\ell_{\rm d}n_\perp\). The cubic Hamiltonian then contains \(-a^3\dot\phi\,(\ell_{\rm b}\sigma_{\rm b}^2+\ell_{\rm d}\sigma_{\rm d}^2)\) in its integrand. A single dark field has no direct linear mixing with the light field, but a pair can couple to it whenever \(\ell_{\rm d}\ne0\).

For derivative interactions, the Legendre transform of the corresponding Lagrangian gives \(\ell_{ij}=\lambda_{ij}-\rho_i\rho_j/F_{\mathrm{EFT}}\) at this order. We take \eqref{m:eq:2} and the two light contacts as the defining Hamiltonian. Independent vertices generated by matching another Lagrangian require separate matching and power counting.

Use the shape convention $S_{\rm phys}=(k_1k_2k_3)^2B_\phi$. The physical exchange amplitudes are
\begin{equation}
\begin{gathered}
a_{i,\rm phys}=\frac{\rho_i^2}{4F_{\rm EFT}},\quad
q_{ii,\rm phys}=\frac{\ell_{ii}\rho_i^2}{2},\\
q_{12,\rm phys}=\ell_{12}\rho_1\rho_2.
\end{gathered}\label{m:eq:4}
\end{equation}
Separate their common scale by $\theta_{\rm phys}=\gamma\theta$, where $\theta=(a_1,a_2,q_{11},q_{12},q_{22})$ consists of amplitude ratios, and put $S=S_{\rm phys}/\gamma$. The normalized exchange shape is
\begin{equation}
\begin{split}
S={}&a_1T(\mu_1)+a_2T(\mu_2)+q_{11}D(\mu_1,\mu_1)\\
&+q_{12}D(\mu_1,\mu_2)+q_{22}D(\mu_2,\mu_2).
\end{split}
\label{m:eq:3}
\end{equation}
These are five locally independent coordinates for nonzero mixings and free symmetric $\ell$. We use a fixed Euclidean metric on $\theta$ and strictly positive $a_i$ baselines, permitting sufficiently small tangent perturbations. No template is separately rescaled.

For the weak-coupling comparison in Secs.~\ref{m:sec:4} and~\ref{m:sec:5} choose \(\gamma=g^4\), \(F_{\rm EFT}=g^{-2}\), and the positive mixing branch,

\begin{equation}
\rho_i=2g\sqrt{a_i},\qquad
\ell_{ii}=\frac{g^2q_{ii}}{2a_i},\qquad
\ell_{12}=\frac{g^2q_{12}}{4\sqrt{a_1a_2}}.
\label{m:eq:46}
\end{equation}

A response to a unit ratio displacement has physical size \(\gamma\) times the reported singular value. Contact amplitudes are divided by the same \(\gamma\); their span, and therefore their free projection, is unchanged.

\subsection{Exchange and contact shapes}\label{m:sec:2.2}

The functions $T(\mu;k)$ and $D(\alpha,\beta;k)$ are the complete single- and double-exchange bispectrum shapes, including all external permutations. They are respectively linear and bilinear in the physical light--heavy mixed propagator, with $D(\alpha,\beta)=D(\beta,\alpha)$. Their explicit Schwinger--Keldysh (SK) integrals and normalization are given in Appendix~\ref{m:sec:A} \cite{ref1,ref18,ref26}.

Local interactions of the light field can also contribute a smooth bispectrum. Allowing them to vary asks whether the apparent exchange information could instead be attributed to these interactions, as motivates background orthogonalization in collider searches \cite{ref3}. The background extension adds independent local cubic Hamiltonian terms

\begin{equation}
H_{\mathrm{ct}}=\int d^3x\,a^3
\left[\frac{g_t}{3!}\dot\phi^3+
\frac{g_s}{2a^2}\dot\phi(\nabla\phi)^2\right].
\label{m:eq:7}
\end{equation}

On \(k=(r,1,1)\), their exact shapes, with overall constants absorbed into free amplitudes, are

\begin{equation}
\begin{gathered}
C_t(r)=\frac{6r}{(2+r)^3},\\
C_s(r)=\frac{r(r^4+6r^3+4r^2-30r-32)}{2(2+r)^3}.
\end{gathered}
\label{m:eq:8}
\end{equation}

The physical normalization is \(S_{{\rm ct},{\rm phys}}=-g_tC_t/12-g_sC_s/4\), and the normalized contact shape is \(S_{\rm ct}=S_{{\rm ct},{\rm phys}}/\gamma\). We fit the two contact coefficients independently. A particular single-clock effective field theory can relate them to its quadratic action \cite{ref7}. 

\subsection{Fitting the masses and the contact amplitudes}\label{m:sec:2.3}

The comparison is between nearby interaction choices after their best linear compensation by masses and contacts. A small residual means that the fitted shape changes little along that amplitude direction. To make this comparison quantitative, the shape norm and the size of a parameter perturbation must both be specified.

The Hilbert space and parameter norm are fixed as

\begin{equation}
\begin{gathered}
\mathcal H_R=L^2([R/100,R],d\log r;\mathbb R),\\
\|\Delta\theta\|^2=\sum_{j=1}^{5}(\Delta\theta_j)^2.
\end{gathered}
\label{m:eq:9}
\end{equation}

Initially write \(\mathcal H=\mathcal H_R\). The baseline is \(R\)=0.1, and each limit in \(\delta\) holds \(R\) fixed. No individual template column is renormalized as masses or windows change. Define the amplitude operator

\begin{equation}
\begin{gathered}
\mathsf H_\delta=\bigl[T(\mu_-),T(\mu_+),D(\mu_-,\mu_-),\\
 D(\mu_-,\mu_+),D(\mu_+,\mu_+)\bigr],\qquad
\mu_\pm=m\pm\delta/2.
\end{gathered}
\label{m:eq:10}
\end{equation}

and genuine mass columns \(g_i=\partial_{\mu_i}(\mathsf H_\delta\theta)\). Write \(G=[g_1,g_2]\), let \(B\) be either zero or \(\operatorname{span}\{C_t,C_s\}\), and denote orthogonal-complement projection by \(Q_V\). The amplitude response after fitting the masses and contact terms is

\begin{equation}
A_B=Q_{G+B}\mathsf H_\delta.
\label{m:eq:11}
\end{equation}

The weakest response has the direct fitting interpretation
\begin{equation}
\sigma_5(A_B)=\min_{\|v\|=1}\ \inf_{w\in\mathbb R^2,\,b\in B}
\|\mathsf H_\delta v+Gw+b\|_{\mathcal H}.
\label{m:eq:profile_min}
\end{equation}
It is the smallest shape change left by a unit coupling displacement after optimizing both mass shifts and the contact amplitudes. The baseline has fixed mean \(m\). The fit in \eqref{m:eq:11} varies both masses independently.

The numerical coefficients depend on the amplitude metric, but the powers are invariant under regular changes of amplitude coordinates. For \(\theta=f(\vartheta)\), at fixed masses and contacts, let \(\mathsf J_\theta=\partial\theta/\partial\vartheta\) be invertible. Then
\begin{equation}
\sigma_{\min}(\mathsf J_\theta)\sigma_5(A_B)
\le\sigma_5(A_B\mathsf J_\theta)
\le\|\mathsf J_\theta\|\sigma_5(A_B).
\label{m:eq:coordinate_bounds}
\end{equation}
The bounds follow by changing variables in the unit-vector minimization. If \(\mathsf J_\theta\) and its inverse remain bounded as \(\delta\to0\), the smallest singular value retains its vanishing order. This includes conversion to physical couplings through \eqref{m:eq:4} at fixed \(\gamma,F_{\rm EFT}\) and nonzero mixings.

The gap \(\delta\) is a difference of oscillation frequencies. At fixed positive \(m\), \eqref{m:eq:1} gives \(M_+-M_-=[m/\sqrt{9/4+m^2}]\delta+O(\delta^3)\), so the collision powers also describe the physical mass gap in Hubble units.

\section{Alignment compensation}\label{m:sec:3}

Consider the same unequal-mixing example used for the loop in Fig.~\ref{m:fig:3}. Its five amplitude ratios are \(\theta=(1,\tfrac12,h,0,h/2)\), with \(h=0.9\). The first heavy field carries twice the exchange weight of the second. Transfer a small weight \(s\) from the first field to the second while keeping the two vertices that each couple a heavy pair to the light field fixed. This changes the amplitudes by \(s(-1,1,-h,0,h)\). At fixed masses the change in the tree bispectrum is linear in the frequency gap \(\delta\). How much of it can a mass refit hide?

Write \(F(\mu)=T(\mu)+hD(\mu,\mu)\), so that the baseline tree shape is \(F(\mu_-)+F(\mu_+)/2\). Accompany the weight transfer by shifts \((\Delta\mu_-,\Delta\mu_+)=-s\delta(1/2,1)\). Differentiating at \(s=0\), at each fixed momentum configuration, gives
{
\[
\left.\frac{d S_{\rm tree}}{ds}\right|_0
=F(\mu_+)-F(\mu_-)-\frac{\delta}{2}\,[F'(\mu_-)+F'(\mu_+)]
=-\frac{\delta^3}{12}F'''(m)+O(\delta^5).
\]}
The difference between the two exchange shapes is the integral of \(F'\) between the two masses. The chosen mass shifts subtract the trapezoidal approximation to that integral. The cubic remainder is the first distortion left by this particular displacement. A fit over all amplitudes, masses and contact terms can change its coefficient. Theorem~1 gives the condition under which the weakest fitted response retains this cubic power.

Write \(T_n=\partial_\mu^nT(\mu)|_{\mu=m}\) and \(D_{pq}=\partial_\alpha^p\partial_\beta^qD(\alpha,\beta)|_{\alpha=\beta=m}\), with \(T=T_0\) and \(D=D_{00}\). At coincidence the two mass columns are combinations of \(T_1\) and \(D_{10}\):

\begin{equation}
\begin{gathered}
G_0=[T_1,D_{10}]L,\qquad L=\begin{pmatrix}a_1&a_2\\b_1&b_2\end{pmatrix},\\
b_i=2q_{ii}+q_{12}.
\end{gathered}
\label{m:eq:12}
\end{equation}

The physical map \eqref{m:eq:4} gives \(b_i=\rho_i(\ell\rho)_i/\gamma\) and therefore

\begin{equation}
\det L=\frac{\rho_1\rho_2}{4F_{\mathrm{EFT}}\gamma^2}
\det[\rho,\ell\rho].
\label{m:eq:13}
\end{equation}

For nonzero mixings and finite nonzero \(F_{\mathrm{EFT}}\), the rank-one condition is exactly \(\ell\rho\parallel\rho\). It expresses alignment of the mixing vector with an eigenvector of the double-exchange matrix, and permits unequal species amplitudes.

Generically the coincident mass columns span both first-derivative shapes, allowing mass shifts to absorb both leading odd amplitude directions. At alignment they span only one combination. A second direction survives if we subtract the first mass column from the rescaled second column and divide by the frequency gap. This change in the limiting nuisance plane is the mechanism behind the different weak powers in Table~\ref{m:tab:1}. Setting \(\delta=0\) at the outset loses this direction. The leading squeezed signal alone contains two complex coefficients at distinct frequencies and hence at most four real amplitude combinations. The full shapes add analytic terms and nonanalytic descendants beginning at \(r^{5/2}\), which carry topology-dependent information. The limit below keeps the fitting window fixed as the mass gap vanishes.

Symmetry gives \(D_{pq}=D_{qp}\); in particular, \(D_{10}\) is half the full diagonal derivative. We assume Hilbert-norm analyticity near \(m>0\).

\subsection{Known masses, generic refitting, and alignment}\label{m:sec:3.1}

For known masses, independence of \(T,D,T_1,D_{10},D_{11}\) modulo \(B\) gives singular-value orders \((0,0,1,1,2)\), where an order p means a positive leading multiple of \(|\delta|^p\). If \(\det L\ne0\) and \(T,D,T_1,D_{10},T_2,D_{20},D_{11}\) are independent modulo \(B\), refitting both masses gives \((0,0,2,2,2)\). Appendix~\ref{m:sec:B.1} derives the invertible quadratic coefficient matrix.

At alignment we can write

\begin{equation}
\begin{gathered}
a_1=a,\quad a_2=ta,\quad b_1=b,\quad b_2=tb,\\
a\ne0,\qquad t>0.
\end{gathered}
\label{m:eq:14}
\end{equation}

Let \(c=q_{12}\), \(N=(2a^2+b^2/2)^{1/2}\), \(\lambda=\sqrt6 c(1-1/t)/(2N)\) and \(M=(1+\lambda^2)^{1/2}\). The shapes \(\bar C_B\) and \(k_B\) below are the quadratic and cubic distortions left after fitting all stronger responses. Appendix~\ref{m:sec:B} gives their explicit construction and the derivative combinations \(R,K\).

\textbf{Theorem 1 (aligned spectrum).} If the seven functions \(T,D,T_1,D_{10},R,D_{11},K\) are independent modulo \(B\), then the amplitude singular-value orders are \((0,0,1,2,3)\). In particular,

\begin{equation}
\begin{aligned}
\sigma_4(A_B)&=\delta^2M\|\bar C_B\|[1+o(1)],\\
\sigma_5(A_B)&=|\delta|^3\|k_B\|/M[1+o(1)].
\end{aligned}
\label{m:eq:17}
\end{equation}

The weakest amplitude vector tends, up to sign, to

\begin{equation}
\begin{gathered}
z_3=(u+\lambda v_0)/M,\\
u=(-a,a,-b/2,0,b/2)/N,\\
v_0=(0,0,1,-2,1)/\sqrt6.
\end{gathered}
\label{m:eq:18}
\end{equation}

The aligned weak direction combines a transfer of amplitude between species with a second difference among the three double-exchange channels. Mass refitting can therefore hide a correlated change of several interactions. Compared with generic couplings, alignment leaves one response at linear order but delays the weakest one to cubic order.

\subsection{Departures from alignment}\label{m:sec:3.2}

Depart transversely from alignment through \(b_2=tb+\varepsilon\), holding a, \(t\), b, and c fixed. The numerical baseline is

\begin{equation}
\begin{gathered}
\theta(\varepsilon)=(1,0.5,0.7,0.4,0.25+\varepsilon/2),\\
m=1.5,\qquad \det L=\varepsilon.
\end{gathered}
\label{m:eq:19}
\end{equation}

\textbf{Theorem 2 (signed crossover).} Suppose the eight functions
\begin{equation}
T,D,T_1,D_{10},R,D_{11},D_{20},K
\label{m:eq:20}
\end{equation}
are independent modulo $B$. Put $s=|\delta|+|\varepsilon|$. Uniformly as $(\delta,\varepsilon)\to(0,0)$ with $\delta\ne0$,
\begin{equation}
\sigma_5(A_B)=\frac{\delta^2}{M}
\|\delta k_B+\varepsilon j_B\|[1+O(s)].
\label{m:eq:minimum}
\end{equation}
The three weak values have two-sided orders
\begin{equation}
(\sigma_3,\sigma_4,\sigma_5)
\asymp(\delta^2/s,\delta^2,\delta^2s).
\label{m:eq:22}
\end{equation}
Here \(j_B\) is the residual shape generated by a small departure from alignment, after fitting the same competing changes. The full coefficient formulas and proof are in Appendix~\ref{m:sec:B}. For $|\delta|\ll|\varepsilon|\ll1$, the quadratic coefficients scale as $(|\varepsilon|^{-1},1,|\varepsilon|)$, connecting generic and aligned fits. At fixed nonzero $\varepsilon$, we compute the quadratic coefficients from the projected derivatives at those couplings.

For a fixed ray \(x=\varepsilon/\delta\), the cubic coefficient is \(\|k_B+xj_B\|/M\). Its minimum occurs at

\begin{equation}
\begin{gathered}
x_{*B}=-\frac{\langle k_B,j_B\rangle}{\|j_B\|^2},\\
\kappa_{*B}=\frac1M\sqrt{\|k_B\|^2-\frac{\langle k_B,j_B\rangle^2}{\|j_B\|^2}}>0.
\end{gathered}
\label{m:eq:23}
\end{equation}

The vectors \(k_B\) and \(j_B\) describe residual shape distortions after stronger amplitude directions, mass shifts, and contacts have been removed. The valley occurs when the distortion from coupling misalignment partially cancels the distortion left by the mass separation. Its location depends on their signed inner product, so a small departure from exact alignment can initially make reconstruction harder. Independence excludes exact leading cancellation, while a small angle between these vectors permits a deep nonzero minimum. The unit-amplitude spectrum is summarized in Table~\ref{m:tab:1}. Common rescaling of all baseline amplitudes leaves the nuisance span unchanged. A weak-coupling realization and its relation to the loop strength are specified in Section~\ref{m:sec:4}.

\begin{table}[tbp]
\centering\small\setlength{\tabcolsep}{4pt}\renewcommand{\arraystretch}{1.25}
\begin{tabularx}{\textwidth}{@{}p{.2\textwidth}Xc@{}}
\toprule
Mass treatment & Coupling condition & Five singular orders \\ \midrule
Known & Independent mass derivatives & $(0,0,1,1,2)$ \\
Fitted & Generic, $\det L\ne0$ & $(0,0,2,2,2)$ \\
Fitted, two free contacts & Aligned, $\ell\rho\parallel\rho$ & $(0,0,1,2,3)$ \\
\bottomrule
\end{tabularx}
\caption{Tree-level hierarchy under the corresponding derivative-independence assumptions. An order p denotes a positive multiple of $|\delta|^p$; squared sensitivities have twice these powers.}\label{m:tab:1}
\end{table}

\subsection{Why extra triangles and contacts preserve the power}\label{m:sec:3.3}

The distinction between changing a coefficient and changing a power can be made independently of the isosceles norm. Let $\Omega$ be a compact domain of positive, nondegenerate triangles, and assume mass analyticity in \(C(\Omega)\). Let \(\mathcal O:C(\Omega)\to Y\) be a fixed bounded linear observation into a real Hilbert space, acting on the signal and all nuisance shapes. Weighted shape norms of finite measure and finite sampling are examples. Keep the original amplitude metric and one common parameter fit.

\textbf{Proposition 3 (kinematic persistence).} The smallest amplitude response satisfies, uniformly near alignment,

\[
\sigma_5\!\left(Q_{\mathcal O G+\mathcal O B}\mathcal O\mathsf H\right)
\le C|\delta|^2(|\delta|+|\varepsilon|).
\]

In particular it is at most cubic on exact alignment. If the eight functions in \eqref{m:eq:20} remain independent modulo the observed contacts, Theorem 2 holds in Y, with its coefficients recomputed in that space. Thus the aligned cubic upper bound becomes a positive cubic asymptote.

The upper bound follows by applying the observation and nuisance projection to the pointwise compensation \eqref{m:eq:25}. No relation between the external momenta enters that identity. The compensating mass shifts are common to all triangles, so expanding the domain cannot force this weak direction to respond at quadratic order. A lossy observation can instead make it weaker; positivity of the cubic coefficient is a separate independence statement.

For a continuous band adjoining the isosceles slice with positive interior density, independence follows from the slice criterion: a continuous relation vanishing in the band also vanishes on its boundary. Thus the cubic upper bound has a positive coefficient in that norm. Appendix~\ref{m:sec:B} gives the common cancellation and its lower-bound argument.

The physical independence condition follows from the relative phases of single and double exchange and the first nonanalytic descendant. Appendix~\ref{m:sec:C} shows that their nonzero values establish the eight exchange directions in \eqref{m:eq:20} modulo the two analytic contacts. Contacts can approximate an oscillatory residual on a finite window, but cannot cancel its noninteger powers and logarithms exactly. Fitting the two contacts removes the part of the residual shape that lies in their span. Appendix~\ref{m:sec:B.2} gives the resulting change in the coefficients.

\section{Tree protection}\label{m:sec:4}

Both ends of a heavy path sourced by the light field are bright. At alignment the cubic interaction preserves the heavy species in this basis. To sample dark propagation, the path must change species through an off-diagonal squared-mass insertion and change back before it ends. A closed triangle can carry the dark field around all three sides. Diagram~\ref{diag:paths} shows the two possibilities for the same three external light fields.

\begin{diagram}[htbp]
\centering
\begin{tikzpicture}[x=1cm,y=1cm,color=black,font=\small,
light/.style={line width=.55pt},
bright/.style={line width=1.05pt},dark/.style={line width=1.05pt,dash pattern=on 4pt off 2pt},
bulk/.style={circle,draw=black,line width=.65pt,preaction={fill=white},
  pattern=north east lines,pattern color=black,minimum size=7pt,inner sep=0pt,outer sep=0pt},
boundary/.style={rectangle,draw=black,fill=white,line width=.65pt,minimum size=4.5pt,inner sep=0pt,outer sep=0pt}]
\begin{scope}
\node[font=\footnotesize\bfseries] at (0,2.05) {(a) Tree with two mass insertions};
\draw[bright] (-2,0)--(-1,0) (1,0)--(2,0);
\draw[dark] (-1,0)--(0,0)--(1,0);
\foreach \x in {-1,1}{
  \draw[line width=1pt] (\x-.08,-.09)--(\x+.08,.09) (\x-.08,.09)--(\x+.08,-.09);
  \node[below=4pt] at (\x,0) {\(\chi\)};}
\node[bulk] (treeL) at (-2,0) {};
\node[bulk] (treeC) at (0,0) {};
\node[bulk] (treeR) at (2,0) {};
\node[boundary,label={left:\(\phi\)}] (treePhiL) at (-2.8,-.65) {};
\node[boundary,label={above:\(\phi\)}] (treePhiC) at (0,1.35) {};
\node[boundary,label={right:\(\phi\)}] (treePhiR) at (2.8,-.65) {};
\draw[light] (treeL)--(treePhiL) (treeC)--(treePhiC) (treeR)--(treePhiR);
\node[above] at (-1.57,0) {\(\sigma_{\rm b}\)};
\node[above] at (-.54,0) {\(\sigma_{\rm d}\)};
\node[below=3pt] at (0,0) {\(\ell_{\rm d}\)};
\end{scope}
\begin{scope}[xshift=7.25cm]
\node[font=\footnotesize\bfseries] at (0,2.05) {(b) Dark loop without mass insertions};
\draw[dark] (0,.75)--(-1.18,-.34)--(1.18,-.34)--cycle;
\node[bulk] (loopL) at (-1.18,-.34) {};
\node[bulk] (loopC) at (0,.75) {};
\node[bulk] (loopR) at (1.18,-.34) {};
\node[boundary,label={left:\(\phi\)}] (loopPhiL) at (-2.02,-.68) {};
\node[boundary,label={above:\(\phi\)}] (loopPhiC) at (0,1.35) {};
\node[boundary,label={right:\(\phi\)}] (loopPhiR) at (2.02,-.68) {};
\draw[light] (loopL)--(loopPhiL) (loopC)--(loopPhiC) (loopR)--(loopPhiR);
\node at (0,-.04) {\(\sigma_{\rm d}\)};
\end{scope}
\end{tikzpicture}
\caption{Thick solid lines denote bright propagation and dashed lines denote dark propagation. Each thin solid line ends at a square representing an external light field \(\phi\) on the final time slice. At each bulk vertex (hatched circle or mass insertion) we sum over the two Schwinger--Keldysh branches. In (a) the outer circles are linear mixings, the middle circle is the dark cubic vertex, and each cross is a mass insertion \(\chi=M_{\rm bd}^2\). In (b) the three dark cubic vertices give a factor of \(\ell_{\rm d}^3\).}\label{diag:paths}
\end{diagram}

At fixed light phase-space variables, the heavy sector of \eqref{m:eq:2} is Gaussian. This structure provides a common obstruction for the original cubic theory's light-field tree correlators, including its multi-vertex four-point contributions. We integrate out the heavy fields on the full SK contour with its final-time trace, which preserves the in-in response at finite heavy mass \cite{ref54,ref55}.

At the aligned baseline of \eqref{m:eq:14}, define the combined tangent X by

\begin{equation}
X\theta=u+\lambda v_0,\qquad
X(\mu_1,\mu_2)=-\frac{\delta}{2N}(1,t^{-1}).
\label{m:eq:38}
\end{equation}

Dividing \(X\) by \(M\) gives unit amplitude norm. In the basis of Sec.~\ref{m:sec:2.1}, the displacement preserves the source strength \(\|\rho\|\) and both cubic couplings. Only dark propagation and its mixing with the bright field vary. Appendix~\ref{m:sec:D} gives the squared-mass variations

\begin{equation}
\begin{gathered}
XM_{\rm b}^2=0,\quad M_{\rm bd}^2=\frac{2m\sqrt t}{1+t}\delta,\\
XM_{\rm bd}^2=-\frac{\delta^2}{2N\sqrt t},\quad XM_{\rm d}^2=O(\delta).
\end{gathered}
\label{m:eq:39}
\end{equation}

We write \(\chi=M_{\mathrm{bd}}^2\) for the mass insertion in Diagram~\ref{diag:paths}. The remaining gap dependence appears in how the sourced direction accesses the dark field.

To respect the Hamiltonian convention, set \(p=\pi_\phi/a^3\) in the phase-space path integral. The bright source is \(J=\|\rho\|[p+(p^2-(\nabla\phi)^2/a^2)/(2F_{\mathrm{EFT}})]\), so XJ=0. Let \(\mathcal K_{\mathrm b}[p]\) and \(\mathcal K_{\mathrm d}[p]\) be the two diagonal heavy operators, and \(\mathcal C\) their mass-mixing block. Eliminating the unsourced dark field at tree level gives

\begin{equation}
\begin{aligned}
\mathcal K_{\mathrm{eff}}&=\mathcal K_{\mathrm b}
-\mathcal C\mathcal K_{\mathrm d}^{-1}\mathcal C,\\
X\mathcal K_{\mathrm{eff}}&=-(X\mathcal C)\mathcal K_{\mathrm d}^{-1}\mathcal C
-\mathcal C\mathcal K_{\mathrm d}^{-1}(X\mathcal C)\\
&+\mathcal C\mathcal K_{\mathrm d}^{-1}(X\mathcal K_{\mathrm d})
\mathcal K_{\mathrm d}^{-1}\mathcal C
=O(\delta^3).
\end{aligned}
\label{m:eq:40}
\end{equation}

The order follows from \(\mathcal C=O(\delta)\), \(X\mathcal C=O(\delta^2)\), \(X\mathcal K_{\mathrm d}=O(\delta)\) and \(X\mathcal K_{\mathrm b}=0\). Operator ordering and SK branch indices are retained in \eqref{m:eq:40}.

\textbf{Proposition 4 (tree-level protection).} Consider the Hamiltonian \eqref{m:eq:2} at alignment and a positive reference mass. Assume that the Bunch--Davies integrals are regular in the masses on the fixed momentum domain. The tangent \eqref{m:eq:38} changes every fixed tree correlator of the light field by \(O(|\delta|^3)\). The result includes additional quadratic mixing insertions. A stable, mass-regular quadratic resummation has the same upper bound. Any fixed finite collection of such correlators with fixed bounded measurement weights therefore retains a cubic upper bound after a common mass fit; freely fitted light-only contacts cannot remove it.

The source term after bright-field elimination is proportional to \(J^T\mathcal K_{\mathrm{eff}}^{-1}J\). Its variation is cubic by \eqref{m:eq:40}, which proves the proposition before expanding in the light fields. Tree correlators constructed from the resulting vertices and propagators inherit the same order. In Diagram~\ref{diag:paths}(a) the change of a dark propagator has two factors of \(\chi=O(\delta)\) and one \(O(\delta)\) variation of its mass. Varying an insertion instead gives \(\chi\,X\chi=O(\delta^3)\). An individual tree observable can have a vanishing cubic coefficient. For sufficiently weak regular mixing, the original bispectrum's positive cubic coefficient and weak hierarchy persist (Appendix~\ref{m:sec:D}). Huenupi et al.\ resum quadratic mixing exactly for a single entropy field \cite{HuenupiLinear,HuenupiStrong}.

The closed dark triangle in Diagram~\ref{diag:paths} comes from the Gaussian determinant when its cubic coupling is nonzero. With the normalization \eqref{m:eq:46}, contact baselines \(g_t,g_s=O(g^4)\), and a fixed renormalized background, the retained tree signal is \(O(g^4)\). Both an extra mixing pair and the first heavy triangle enter at \(O(g^6)\). The extra tree term remains cubic along the tree compensator, whereas the loop need not. At fixed positive g, both must be included before refitting the masses. The next section constructs the resulting common compensation and proves its weak-coupling stability.

\section{Loop lifting}\label{m:sec:5}

\subsection{What survives when both masses are refitted}\label{m:sec:5.1}

{Write \(\beta_{\rm b}=2n^T\ell n/g^2\) and \(\beta_{\rm d}=2n_\perp^T\ell n_\perp/g^2\) for the bright and dark cubic couplings at alignment.} {At mass coincidence each species can circulate around a triangle. The dark contribution to the normalized shape is \(\eta\beta_{\rm d}^3 L(m)\), since all three vertices carry the dark coupling. Its response to the dark squared mass is \(\eta\beta_{\rm d}^3 L_1/(2m)\), where \(L_1=\partial_m L(m)\). A nonzero response obstructs the original tree compensation. Whether it survives a new common mass fit is a separate rank question.}

{If \(\beta_{\rm d}=0\), the cubic vertex selects only the bright field. In this case the tree compensation also protects the triangle. To see this, factor the heavy determinant into the determinants of \(\mathcal K_{\rm d}\) and \(\mathcal K_{\rm eff}\) in \eqref{m:eq:40}. The dark determinant is independent of the light field. The tangent \(X\) preserves the entire cubic matrix, including its zero entries, so its variation of this determinant is also independent of the light field. The remaining variation is proportional to \({\rm Tr}(\mathcal K_{\rm eff}^{-1}X\mathcal K_{\rm eff})\). Its bispectrum coefficient is \(O(|\delta|^3)\) by \eqref{m:eq:40} and mass regularity. This holds even when the bright coupling is nonzero, for all \(t>0\), with both masses and contacts free. Appendix~\ref{m:sec:aligned-loop} gives the condition for a positive cubic coefficient.}

{In the amplitude coordinates of \eqref{m:eq:15}, the dark coupling vanishes at \(c=bt/(1+t)\) by \eqref{m:eq:H1}. Thus this case includes interacting bright fields and nonzero \(q_{12}\) in the mass basis.} {For an explicit example with a direct dark response, take}

\begin{equation}
\begin{gathered}
\theta_0=(a,ta,ha,0,hta),\qquad \ell=\frac{g^2h}{2}I,\\
a>0,\quad t>0,\quad t\ne1,\quad h\ne0.
\end{gathered}
\label{m:eq:41}
\end{equation}

{Here \(\ell\propto I\) gives \(\beta_{\rm b}=\beta_{\rm d}=h\) and makes the cubic vertex diagonal also in the mass basis. Each mixed-species triangle then has two off-diagonal vertices, so its value and first parameter derivatives vanish at the baseline. This permits a calculation with two single-species kernels while all five amplitudes, including \(q_{12}\), both masses, and both contacts remain free.} {For general aligned couplings the same quadratic law holds if the independent shape responses specified in Appendix~\ref{m:sec:aligned-loop} survive the fit. The condition persists in an open aligned neighbourhood of this example at fixed loop strength. Equal mixing \(t=1\) is exceptional because the two diagonal masses in the bright/dark basis then respond identically to mass refitting.}

Let \(L(\mu)\) denote the renormalized single-species triangle for cubic coupling \(\phi'\sigma^2/2\), with the same shape convention as \eqref{m:eq:3}. The reference kernel's spatial loop integral and SK sum have been evaluated analytically at leading nonanalytic squeezed order by Qin and Xianyu \cite{ref56}. At general external momenta, Ahmed and Hasan obtained the first two mass corrections about conformal coupling and proposed a Legendre representation for arbitrary mass \cite{AhmedHasanMassCorrections,AhmedHasanLegendre}. Matching the three vertices of \eqref{m:eq:2} gives the following shape and local Jacobian at \eqref{m:eq:41}, after division by the common scale \(g^4\):
\begin{equation}
\begin{split}
S_\eta={}&H_{\rm tree}\theta+\eta\biggl[\left(\frac{q_{11}}{a_1}\right)^3L(\mu_1)\\
&+\left(\frac{q_{22}}{a_2}\right)^3L(\mu_2)\biggr],\qquad\eta=g^2.
\end{split}
\label{m:eq:42}
\end{equation}

Here \(H_{\rm tree}=\mathsf H_\delta\), and \(\eta\) is fixed by the chosen EFT scale. Mixed-species loops start quadratically in \(q_{12}\), so \eqref{m:eq:42} specifies the shape and its local derivatives at the baseline. Define \(H_\eta=\partial_\theta S_\eta\), \(G_\eta=(\partial_{\mu_1}S_\eta,\partial_{\mu_2}S_\eta)\), and \(L_j=\partial_\mu^jL(\mu)|_{\mu=m}\). The fitted response is \(Q_{[G_\eta,B]}H_\eta\): the loop and tree share one observable and one mass fit, with their relative weight fixed by the Hamiltonian.

\textbf{Proposition 5 (quadratic minimum with the selected heavy triangle).} Assume mass regularity of the selected renormalized triangle and the derivative independence specified in Appendix~\ref{m:sec:E}. At \eqref{m:eq:41}, for each fixed \(\eta>0\), the five singular orders after the common mass and contact fit are

\begin{equation}
\begin{gathered}
(0,0,0,1,2),\\
\sigma_5=c_{2,\triangle}|\delta|^2+o(\delta^2),\quad c_{2,\triangle}>0.
\end{gathered}
\label{m:eq:43}
\end{equation}

For comparison, the tree-only baseline has orders \((0,0,1,2,3)\). Refitting the masses still cancels the linear loop response. With \(N=a\sqrt{2(1+h^2)}\), the limiting unit weak direction is \(u=(-a,a,-ha,0,ha)^T/N\). It preserves the two ratios \(q_{ii}/a_i\). A mass displacement \(\Delta\mu=\delta(-1,1)^T/[N(1-t)]\) cancels its leading tree response while canceling the leading loop mass response between the species. Appendix~\ref{m:sec:E} gives the remaining quadratic coefficient after this fit.

The triangle contains the branch \(r^{2+2im}\) with a nonzero coefficient, hence \(L_2\) contains \(r^{2+2im}\log^2 r\). Neither the tree branches at frequency \(m\), the analytic contacts, nor \(L,L_1\) can reproduce this term. It prevents exact cancellation of \eqref{m:eq:44}. Appendix~\ref{m:sec:E} shows that the quadratic response remains nonzero after removing the mass and contact responses and the coupling responses at lower orders. The loop changes the leading mass plane for every fixed \(\eta>0\), so the small-gap limit is nonuniform as the loop strength tends to zero.

\textbf{Proposition 6 (stability at weak coupling in the retained Hamiltonian).} Expand \eqref{m:eq:2} and its two light contacts to a fixed order through at least \(g^6\), at a fixed renormalized background. Assume \(g_t,g_s=O(g^4)\), regular dependence on the masses, and the matching and independence conditions of Appendix~\ref{m:sec:E.1}. At \eqref{m:eq:41}, the five singular values after refitting both masses and both contact amplitudes retain orders \((0,0,0,1,2)\) for sufficiently small fixed \(\eta=g^2>0\). The coefficient of the smallest singular value obeys \(c_2(\eta)=c_{20}+O(\eta)\), with \(c_{20}>0\) given in \eqref{m:eq:I10}.

The proof in Appendix~\ref{m:sec:E.1} constructs a new common compensation that fixes both bright and dark diagonal masses. Dark reflection makes its response quadratic even after further mixing. Dividing the dark response columns by the loop strength gives them finite, independent limits. After fitting the masses, contacts, and stronger amplitude directions, the quadratic residual has positive norm. The same quadratic power therefore survives the additional mixing insertions at sufficiently weak coupling.

\subsection{First correction to the squeezed triangle signal}\label{m:sec:5.2}

The first descendant tests the stability of the same physical nonanalytic signal. Write the momenta as \((k,K(1+\epsilon),K(1-\epsilon))\), with \(r=k/K\), \(\epsilon=\xi r/2\) and \(z=i\mu\). Starting from the directional-cut master integral \cite{ref56} and its spatial expansion \cite{ref57}, and retaining the hard seed's time-ordering source \cite{ref27}, we obtain

\begin{equation}
\begin{gathered}
L_{\rm sig}^{[2]}=\frac{(kk_1k_2)^2}{8\pi(k_1+k_2)^6}\operatorname{Re}\Bigl\{
\mathcal C(\mu)(r/4)^{2i\mu}\\
\times\left[1+b(z)r^2+[1+d(z)]\epsilon^2\right]\Bigr\},\\
b(z)=\frac{(z+3)(2z+3)(2z+7)}{32(z+2)^2},\\
d(z)=\frac{z+4}{(z+2)^2(2z+5)}.
\end{gathered}
\label{m:eq:45}
\end{equation}

{The coefficient \(d(z)\) describes the reduced master integral. Restoring the three external legs contributes the additional unit in the bracket with the prefactor displayed above (Appendix~\ref{m:sec:F}).} {We use the same leading template, obtained by setting this bracket to one, in Fig.~\ref{m:fig:3}.} Here \(\mathcal C\) is the physical leading coefficient in Appendix~\ref{m:sec:E}. To obtain the correction we expand both hard endpoints and the spatial loop integral to the next order. We include the shared pole contribution from the hard region and allow the two hard momenta to differ. Appendix~\ref{m:sec:F} derives these terms with the soft-vertex branches combined before taking the physical folded limit. The remaining descendants of this branch start at relative order \(r^4\) for fixed $\xi$. We differentiate \(b\) and \(d\) when forming the two mass derivatives, then refit both masses and contacts to the corrected shape. Since this correction begins at \(r^{4+2im}\), it cannot cancel the leading \(r^{2+2im}\log^2r\) witness.

\section{Three numerical tests of the mechanism}\label{m:sec:6}

All tests use \(m=1.5\), the original Euclidean amplitude metric and the two free contacts. Finite-gap template and mass columns come from the physical BD integrals at the actual two masses. Confluent predictions use analytic mass derivatives of the mixed propagator. The two evaluations share the physical kernel but use separate integral and derivative calculations. Numerical resolutions, kernel normalization and coefficient checks are given in Appendix~\ref{s:sec:S1}.

\subsection{How alignment changes the scaling with mass separation}\label{m:sec:6.1}

\begin{figure}[tbp]\centering
\includegraphics[width=\textwidth]{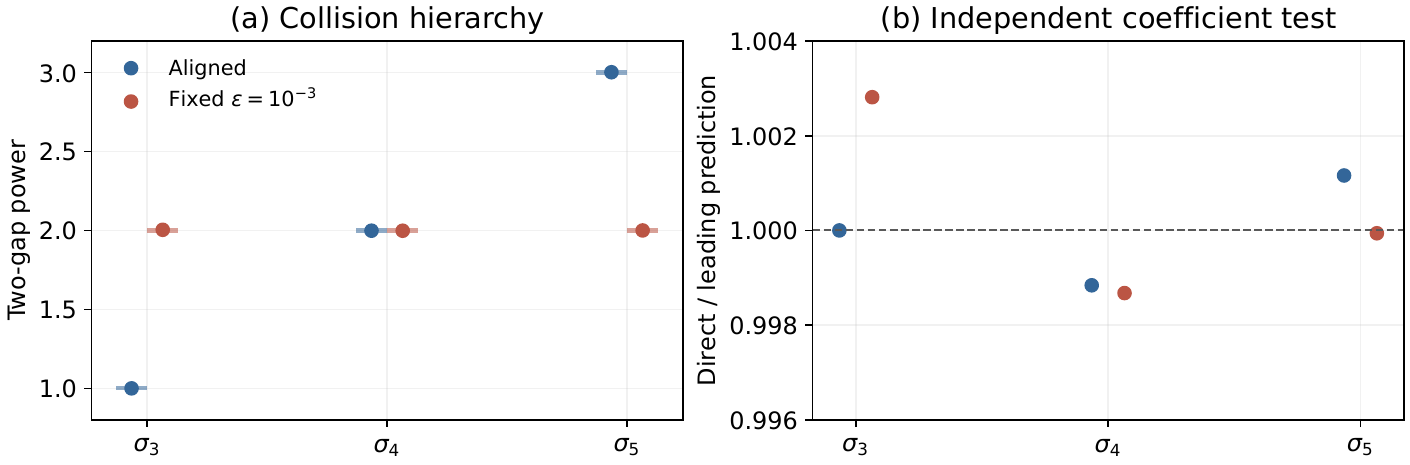}
\caption{The three weakest responses after fitting both masses and both contact amplitudes. Left: two-gap slopes of the three weak singular values; horizontal reference segments show the theoretical orders. Right: direct singular values divided by their independent predictions from mass derivatives at coincidence at the smaller gap. }\label{m:fig:1}
\end{figure}

On the isosceles window \(0.001\le r\le0.1\), compare the aligned baseline \eqref{m:eq:19} with fixed \(\varepsilon=0.001\). Direct calculations at \(\delta=10^{-7}\) and \(5\times10^{-8}\) give weak slopes \((1.000000,1.998357,3.001643)\) and \((2.004063,1.998089,1.999913)\), respectively. Figure~\ref{m:fig:1} compares these powers and their independent leading coefficients. For the misaligned model we calculate the quadratic coefficients directly at \(\varepsilon=0.001\).

The physical rank condition is checked separately from the singular slopes. At the same mean, the phase determinant of Appendix~\ref{m:sec:C} is \(1.7723857068\times10^{-3}\), and both complex residuals at the next order in the squeezed expansion are nonzero. Table~\ref{s:tab:B1} gives their complex values and precision checks; the largest relative integration-refinement change is \(5.3\times10^{-18}\).

\subsection{The signed valley survives contacts and general triangles}\label{m:sec:6.2}

Use the baseline \eqref{m:eq:19} on the band

\begin{equation}
\begin{gathered}
k=(r,1+\xi r/2,1-\xi r/2),\\
0.001\le r\le0.1,\quad0\le\xi\le0.8,\\
d\nu=d\log r\,d\xi/0.8.
\end{gathered}
\label{m:eq:33}
\end{equation}

\begin{figure}[tbp]\centering
\includegraphics[width=\textwidth]{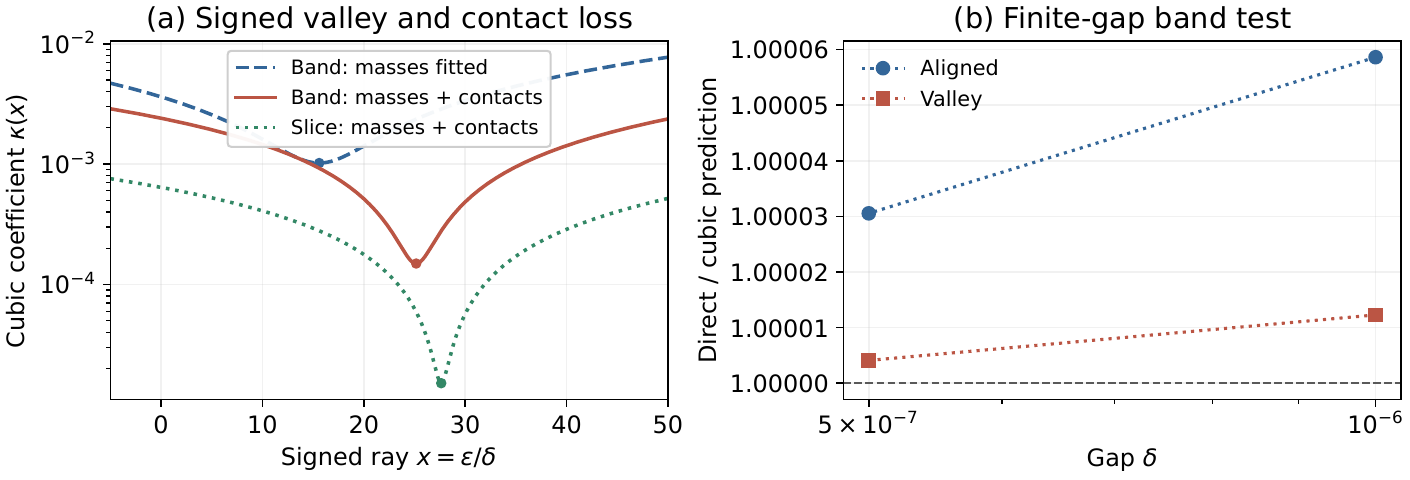}
\caption{The signed valley and coefficient loss on the normalized triangle band. Left: coefficients calculated from derivatives at equal masses with and without contacts; the isosceles curve with both contacts fitted gives an equal-measure comparison. Right: direct band responses divided by the predicted cubic asymptote at $\delta=10^{-6}$ and $5\times10^{-7}$. The same two mass shifts apply to every triangle. }\label{m:fig:2}
\end{figure}

All triangles are nondegenerate, and the normalized angular measure equals the total measure of the isosceles window. One mass pair and one pair of contact coefficients are shared across the band. Figure~\ref{m:fig:2} shows the coefficient \(\kappa_B(x)=\|k_B+xj_B\|/M\), together with direct finite-gap checks at alignment and at the predicted valley.

On the isosceles slice, fitting the contacts reduces the aligned coefficient from \(1.93607\times10^{-3}\) to \(6.40739\times10^{-4}\) and moves the valley from x=30.69320 to 27.63650. On the two-dimensional band, the contact-profiled aligned coefficient is \(2.40498\times10^{-3}\); the valley is at x=25.16742 with coefficient \(1.49182\times10^{-4}\), or 6.203\% of its aligned value. The aligned coefficient retains 66.42\% of the no-contact value. Relative to the equal-measure slice, the aligned and valley coefficients increase by factors 3.75 and 9.87.

The direct band slopes are 3.000040 at alignment and 3.000012 on the valley ray. Adding angular information improves the residual while preserving its cubic order, as required by the common compensation. The cubic coefficient at the displaced minimum remains positive.

\subsection{Loop lifting and finite-gap behavior}\label{m:sec:6.3}

\begin{figure}[tbp]\centering
\includegraphics[width=\textwidth]{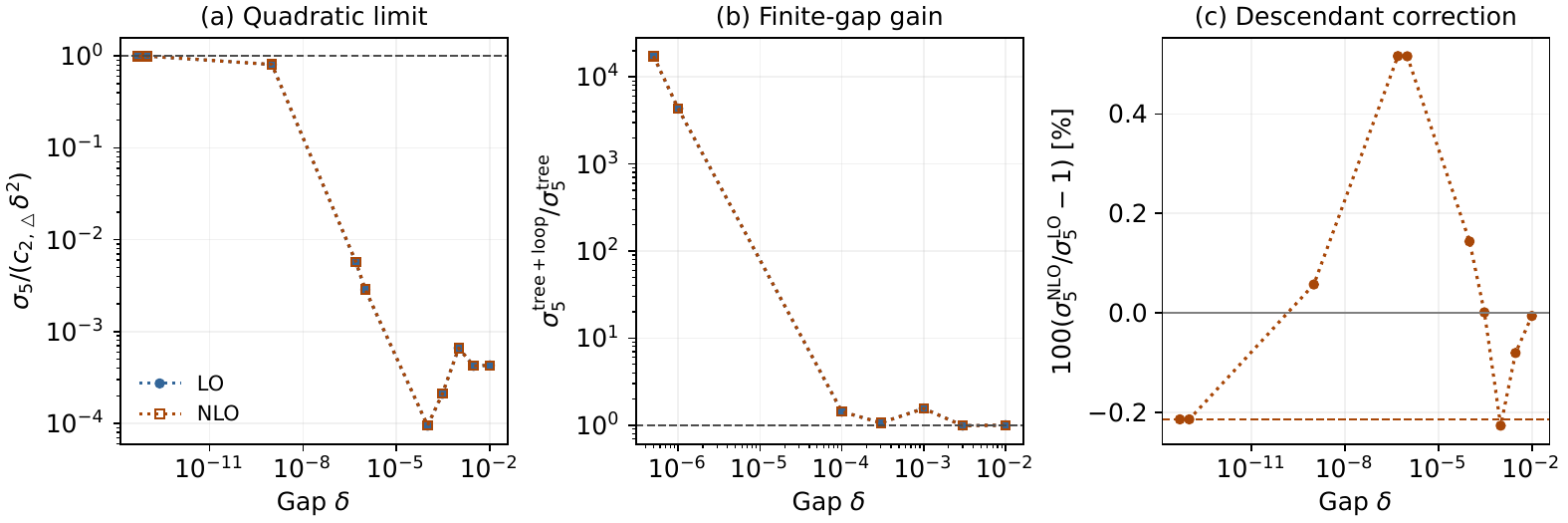}
\caption{Weakest bispectrum response with the heavy triangle. The left panel shows the approach to the quadratic asymptote. The middle panel gives the gain over the tree response at the same gap and couplings. The right panel shows the fractional change in the weakest response when the first correction is added. LO denotes the leading nonanalytic signal and NLO includes its first correction. The dashed line gives the asymptotic change, \(100(c_{2,\rm NLO}/c_{2,\rm LO}-1)\), in percent. Further terms in the full loop can change the gain and the gaps at which it crosses one. The fit absorbs any analytic contribution that is a linear combination of the two contact shapes (Appendix~\ref{m:sec:A}). Dotted segments connect sampled gaps.}\label{m:fig:3}
\end{figure}

For Fig.~\ref{m:fig:3} and Table~\ref{m:tab:2}, use the diagonal aligned baseline \(\theta_0=(1,0.5,0.9,0,0.45)\), \(\eta=0.01\), and the same two-dimensional band. This differs from \eqref{m:eq:19}; all tree/loop gains below compare this single baseline. The loop signal is added to the complete tree shape before fitting both masses and contacts. Its amplitude is fixed by the Hamiltonian coupling map.

At \(\delta=10^{-13}\) and \(5\times10^{-14}\), the tree-only minimum has slope 3.000000. The corrected loop gives five slopes consistent with \((0,0,0,1,2)\): the two weak slopes are 0.999883 and 1.999986, and the other three have absolute values below 0.00042. Table~\ref{m:tab:2} compares the quadratic coefficient with the independent prediction from mass derivatives at coincidence. {The first descendant changes that coefficient by \(-0.2144\%\); integration refinement changes the smallest corrected response by \(1.92\times10^{-6}\) relatively. At this gap the tree and both loop minima retain five significant digits under refinement (Appendix~\ref{s:sec:S1.1}).}

\begin{table}[tbp]
\centering\small\setlength{\tabcolsep}{4pt}\renewcommand{\arraystretch}{1.25}
\begin{tabularx}{\textwidth}{@{}Xrrrr@{}}
\toprule
Triangle signal & \makecell{Weakest\\slope} & $c_{2,\triangle}$ & \makecell{Contact\\retention} & \makecell{Direct /\\prediction} \\ \midrule
Leading & 1.999985 & 0.0038491 & 0.14472 & 0.99999 \\
First descendant & 1.999986 & 0.0038409 & 0.14454 & 0.99999 \\
\bottomrule
\end{tabularx}
\caption{Leading and corrected triangle signals at the same couplings, with both masses and contacts fitted. Slopes use the two smallest base gaps; the coefficient ratio uses the refined direct result at $5\times10^{-14}$ and the prediction from mass derivatives at equal masses on the refined grid. Retention compares with the coefficient obtained when only masses are fitted.}\label{m:tab:2}
\end{table}

{At \(\eta=0.01\), adding the first correction to the leading nonanalytic signal changes the smallest singular value by at most \(0.5165\%\) across the ten sampled gaps. The corrected gain over tree is 1.5505 at \(10^{-3}\) and 1.4319 at \(10^{-4}\), but falls slightly below unity at \(10^{-2}\) and \(3\times10^{-3}\).} Interference can reduce a response because tree and loop enter the same observable. At \(\delta=10^{-6}\), adding the corrected triangle raises the smallest singular value from \(2.54\times10^{-21}\) to \(1.11\times10^{-17}\) in the same norm.

{To locate the onset of the quadratic law, define \(R=\sigma_5^{\rm tree+loop}/[c_{2,\triangle}(\eta)\delta^2]\) using the coefficient from mass derivatives at coincidence. Independently define the finite-gap gain \(G=\sigma_5^{\rm tree+loop}/\sigma_5^{\rm tree}\), comparing the two predictions at the same physical normalization. Both fits vary the two masses and both contacts. We keep the amplitude ratios and momentum band fixed and vary \(\eta=g^2\). Table~\ref{m:tab:strength} brackets the first departure from \(|R-1|\le 0.1\) and the first loss of \(G>1\) as the positive gap increases. Each bracket consists of adjacent sampled gaps.}

\begin{table}[htbp]
\centering\small\setlength{\tabcolsep}{5pt}\renewcommand{\arraystretch}{1.2}
\begin{tabular}{@{}cccc@{}}
\toprule
$\eta$ & \makecell{Gap at exit from\\10\% quadratic band} & \makecell{Gap at first\\gain crossing} & $G$ at $\delta=10^{-3}$ \\ \midrule
$10^{-3}$ & $[4\times10^{-11},8\times10^{-11}]$ & $[6\times10^{-4},10^{-3}]$ & 0.985 \\
$10^{-2}$ & $[5\times10^{-10},10^{-9}]$ & $[10^{-3},3\times10^{-3}]$ & 1.551 \\
$10^{-1}$ & $[10^{-9},7\times10^{-9}]$ & $[3\times10^{-3},10^{-2}]$ & 1.635 \\
\bottomrule
\end{tabular}
\caption{Mass-gap brackets for the corrected nonanalytic template. The lower endpoint satisfies the indicated criterion and the upper endpoint fails it. All 15 base-grid gaps use the tree integrals at the actual masses. The gain crossing brackets a change from enhanced to reduced sensitivity.}\label{m:tab:strength}
\end{table}

At \(\eta=0.01\) and \(\delta=5\times10^{-10}\), \(R=0.9020\); at \(10^{-9}\) it is \(0.8115\). Yet the response already improves by a factor \(1.55\) at \(10^{-3}\), far outside the quadratic band. Reducing \(\eta\) to \(0.001\) moves the quadratic regime to smaller gaps and makes the gain at \(10^{-3}\) fall slightly below unity. Refining the integration at \(10^{-3}\) and \(10^{-2}\) preserves the sign of \(G-1\) for all three strengths.

\section{Implications for interaction reconstruction}\label{m:sec:7}

The reconstruction obstruction is selected by how the light field sources the heavy sector. The displacement \eqref{m:eq:18} redistributes exchange weights while the accompanying mass shifts preserve the sourced response through second order. In the moving heavy basis, it fixes the source strength and cubic matrix while changing dark propagation. At nonzero separation the full-template response can still have full rank; its cubic minimum quantifies the instability of coupling reconstruction near coincidence.

A fixed finite collection of pure-light tree correlators shares the compensation of Proposition 4, even with more momentum configurations. When the dark cubic coupling vanishes, this protection extends to the heavy triangle. At the unequal-mixing reference point and its regular aligned neighbours, the dark vertex leaves a quadratic response after both masses and both contacts are fitted to the sum of tree and loop.

Assume a Gaussian likelihood for an observed data vector, with mean specified by a fixed transfer map $\mathcal O$ and parameter-independent positive-definite covariance $\mathsf C$. With the same ratio-coordinate metric and fixed physical amplitude scale $\gamma$, the locally profiled Fisher matrix is
\begin{equation}
\begin{gathered}
W=\mathsf C^{-1/2}\mathcal O,\qquad
A_{\rm obs}=Q_{WG+WB}\,W\mathsf H,\\
F_{\theta\mid\mu,B}=\gamma^2 A_{\rm obs}^{*}A_{\rm obs}.
\end{gathered}\label{m:eq:obs}
\end{equation}
For the loop fit, $\mathsf H$ and $G$ contain the amplitude and mass derivatives of the summed signal $S_\eta$, at fixed $\eta$. If shape independence survives the transfer, the smallest Fisher eigenvalue scales as $\gamma^2|\delta|^6$ for the aligned tree and $\gamma^2|\delta|^4$ for the selected tree plus triangle at fixed nonzero loop strength. The corresponding forecast standard errors scale as $\gamma^{-1}|\delta|^{-3}$ and $\gamma^{-1}|\delta|^{-2}$. These scalings apply to the least constrained combination within the local linear (Fisher) approximation.

Applying Eq.~\eqref{m:eq:obs} to CMB or large-scale-structure data requires the appropriate transfer and covariance \cite{ref3,ref46,ref49,ref48,ref47}. A fixed bounded transfer preserves the tree upper bound; a positive observed coefficient also requires independence in the measured space. The physical amplitude scale and coefficient size then determine whether the change of order matters at a given mass gap. For the corrected triangle at \(\eta=0.01\) in Fig.~\ref{m:fig:3}(b), the gain ranges from \(0.986\) to \(1.55\) at the sampled gaps \(10^{-4}\leq\delta\leq10^{-2}\). At \(\delta=10^{-6}\), the gain reaches \(4.34\times10^3\), while the smallest singular value is still only \(1.11\times10^{-17}\). The large ratio reflects the small tree response at this gap.

The ordered limits explain why a perturbatively small loop can change that power. {At the baseline of Proposition 5 and fixed nonzero loop strength, the dark-sector mass derivative adds an independent direction to the common fit.} Taking the loop strength to zero first removes that direction and recovers the cubic tree law. The quadratic asymptotic range can therefore shrink with the loop strength, consistently with perturbative decoupling.

The main result is a physical criterion for a compensation shared by tree correlators and a quantum contribution that obstructs it. The next calculation is the common response of the full renormalized loop, including its analytic part, away from the specified aligned baseline. Analytic cutting methods \cite{ref56,ref57}, numerical loop integration \cite{ref58}, and loop differential equations \cite{ref31} provide routes to that extension.

\section*{Conflict of interest}
The author declares no competing interests.

\section*{Data availability}
The data and code supporting the findings are included in the ancillary files accompanying this preprint. They include the integral caches, numerical records, symbolic checks, analysis and plotting scripts, and execution instructions for the three core tests. The accompanying README maps each figure and table to the corresponding calculation and expected output, including the effective-precision test in Appendix~\ref{s:sec:S1.1}. No observational data were used.

\FloatBarrier
\appendix
\section{Physical mixed propagator and regularity}\label{m:sec:A}

The mixed propagator packages the transfer from a heavy fluctuation to a light external leg, including the Schwinger--Keldysh initial-state prescription \cite{ref18,ref26}. Its dimensionless form obeys

\begin{equation}
f_\mu''-2f_\mu'/x+(1+M^2/x^2)f_\mu=-e^{-ix}.
\label{m:eq:A1}
\end{equation}

The differential equation alone does not fix the physical boundary condition. An exact SK representation is obtained from

\[
\begin{gathered}
w(x)=\frac{\sqrt\pi}{2}e^{-\pi\mu/2}x^{3/2}H^{(1)}_{i\mu}(x),\\
\mathcal A(x)=\int_x^\infty t^{-2}\bar w(t)e^{-it}dt,\\
\mathcal B(x)=\int_0^x t^{-2}w(t)e^{-it}dt.
\end{gathered}
\]

\begin{equation}
\begin{gathered}
\mathcal A_0=\frac{\pi e^{i\pi/4}}{\sqrt2\cosh(\pi\mu)},\\
f_\mu=-i\{w\mathcal A+\bar w(\mathcal B-\mathcal A_0^*)\}.
\end{gathered}
\label{m:eq:A2}
\end{equation}

Bars indicate real-axis conjugation followed by analytic continuation. The Frobenius expansion contains branches \(x^{3/2\pm i\mu}\) with even descendants and an analytic particular solution \(\sum_{n\ge2}a_nx^n\), where

\begin{equation}
\begin{gathered}
a_n=\frac{-(-i)^{n-2}/(n-2)!-a_{n-2}}{n(n-3)+M^2},\\a_0=a_1=0.
\end{gathered}
\label{m:eq:A3}
\end{equation}

Differentiating these coefficients gives the mass derivatives without differencing nearly identical integrated shapes. On a compact positive-mass neighbourhood, the Wick-contour integrands and their mass derivatives admit integrable exponential bounds with logarithmic endpoint factors. This gives the required Hilbert analyticity on the fixed window. Alternative exact representations and kinematic degenerate limits are developed in \cite{ref8}; those kinematic limits differ from the two-mass collision here. No limit through \(\mu\) equal to zero, or simultaneous shrinking-window limit, is included.

Let \(f_\mu(x)\) be the physical mixed propagator defined in Appendix~\ref{m:sec:A}, and set \(d_{bc}=(k_a^2-k_b^2-k_c^2)/2\). Including all three external permutations,

\begin{equation}
\begin{gathered}
T(\mu;k)=-\frac1{k_1k_2k_3}\operatorname{Im}\sum_a\int_0^\infty\frac{dt}{t^2}\\
\times f_\mu(k_at)e^{-i(k_b+k_c)t}\mathcal V_a(t),\\
\mathcal V_a(t)=k_b^2k_c^2t^2+d_{bc}(1+ik_bt)(1+ik_ct).
\end{gathered}
\label{m:eq:5}
\end{equation}

\begin{equation}
\begin{gathered}
D(\alpha,\beta;k)=\frac1{k_1k_2k_3}\operatorname{Im}\sum_c\int_0^\infty\frac{dt}{t^2}\\
\times k_c^2e^{-ik_ct}\mathcal P_{\alpha\beta}(k_at,k_bt),\\
\mathcal P_{\alpha\beta}(x,y)=\frac{f_\alpha(x)f_\beta(y)+f_\beta(x)f_\alpha(y)}2.
\end{gathered}
\label{m:eq:6}
\end{equation}

Here a, b, c denote distinct legs and the integrals carry the BD prescription. In particular, \(D(\alpha,\beta)=D(\beta,\alpha)\). These physical Schwinger--Keldysh kernels use the interaction structure of \cite{ref1}, the in-in prescription \cite{ref18}, and the mixed-propagator organization of \cite{ref26}. Their respective linear and bilinear dependence on the heavy transfer controls the mass-response geometry.

On general triangles, with \(K_T=k_1+k_2+k_3\), the same operators give

\begin{equation}
\begin{aligned}
C_t(k)&=\frac{6k_1k_2k_3}{K_T^3},\\
C_s(k)&=\frac1{k_1k_2k_3}\sum_a k_a^2d_{bc}\\
&\quad\times\left[\frac1{K_T}+\frac{k_b+k_c}{K_T^2}+\frac{2k_bk_c}{K_T^3}\right].
\end{aligned}
\label{m:eq:E1}
\end{equation} One coefficient multiplies each contact across all momenta.

{Write \(C=[C_t,C_s]\). A finite subtraction \(C f(\theta,\mu)\), even with parameter-dependent coefficients, changes the two derivative matrices to \(\mathsf H+C\partial_\theta f\) and \(G+C\partial_\mu f\). Its effect cancels exactly because
\[
 Q_{[G+C\partial_\mu f,\,C]}(\mathsf H+C\partial_\theta f)
 = Q_{[G,\,C]}\mathsf H .
\]
The set of local bispectrum shapes extends to higher derivative order \cite{ref42}. For example, the light interaction \((a^{-2}\nabla^2\phi)^3\) in the physical-volume action gives a shape proportional to \(P\int_0^\infty dy\,y^2 e^{-K_Ty}\prod_i(1+k_i y)\), with \(P=k_1k_2k_3\). The \(y^5\) term gives \(120P^2/K_T^6\), while both shapes in \eqref{m:eq:E1} have total-energy poles of order at most three. This higher-derivative example is analytic in the soft momentum at fixed hard energies and is independent of both fitted contacts.}

\section{Confluence proof and common compensation}\label{m:sec:B}

The mass-derivative combinations and projected shapes used in Theorems 1 and 2 are given below.

\begin{equation}
\begin{gathered}
N=\sqrt{2a^2+b^2/2},\quad r_t=b-c(1+1/t),\\
\lambda=\frac{\sqrt6c(1-1/t)}{2N},\quad M=\sqrt{1+\lambda^2},\\
F_1=aT_1+bD_{10},\quad R=aT_2+bD_{20}+r_tD_{11},\\
K=-\frac{aT_3+bD_{30}+3r_tD_{21}}{12N},\\
E=-\frac{D_{20}+D_{11}}{4tN},\quad C=D_{11}/\sqrt6,\\
L_w=(-bT_1/2+2aD_{10})/N.
\end{gathered}
\label{m:eq:15}
\end{equation}

Here c denotes \(q_{12}\). Introduce

\[
\begin{gathered}W_1=\operatorname{span}\{T,D,T_1,D_{10},R\},\\W_2=W_1+\operatorname{span}\{D_{11}\}.\end{gathered}
\]

\begin{equation}
\begin{gathered}
\bar C_B=Q_{W_1+B}C,\\
k_B=Q_{W_2+B}K,\quad j_B=Q_{W_2+B}E.
\end{gathered}
\label{m:eq:16}
\end{equation}

Let \(U_B=B+\operatorname{span}\{T,D,F_1\}\), \(f_B=Q_{U_B}L_w\), and \(r_B=Q_{U_B}R\).

Under the assumptions of Theorem 2, the complete weak coefficients are as follows. Uniformly over all approaches \((\delta,\varepsilon)\to(0,0)\) with \(\delta\ne0\), writing \(\eta=|\delta|+|\varepsilon|\),

\begin{equation}
\begin{aligned}
\sigma_3(A_B)&=\frac{\delta^2\|f_B\wedge r_B\|}
{\|(\varepsilon/t)(a/N)f_B+\delta r_B\|}[1+O(\eta)],\\
\sigma_4(A_B)&=\delta^2M\|\bar C_B\|[1+O(\eta)],\\
\sigma_5(A_B)&=\frac{\delta^2}{M}\|\delta k_B+\varepsilon j_B\|[1+O(\eta)].
\end{aligned}
\label{m:eq:21}
\end{equation}

The proof separates the compensations that have distinct physical roles. Contact projection removes shape changes attributable to local light-field interactions. The actual mass derivatives then remove changes attributable to moving the heavy frequencies. Finally, eliminating the stronger amplitude combinations exposes the residual competition between mass separation and coupling misalignment. Keeping these operations in a common moving frame is necessary because the mass-response plane changes as alignment is approached.

The contact case reduces exactly to the no-contact case in \(B^\perp\), because

\begin{equation}
Q_{G+B}\mathsf H=Q_{\operatorname{ran}(Q_BG)}Q_B\mathsf H.
\label{m:eq:24}
\end{equation}

The projections generally do not equal \(Q_BQ_G\mathsf H\). Since \(B\) is mass independent, projection commutes with all Taylor derivatives. It therefore suffices to explain the cancellation and uniform lower bounds before this fixed projection.

Set \(e=\varepsilon/t\) and

\[
\begin{gathered}
w=(b/2,-b/2,-a,0,a)/N,\\
u_e=(1+eb/(4N^2))u+ea w/(2N^2),\\
S=(g_1+g_2/t)/2.
\end{gathered}
\]

The vectors \(u\), \(w\), \(v_{0}\) are orthonormal. Direct Taylor expansion, including the second-order term of the actual mass sum S, gives

\begin{equation}
\mathsf H(u_e+\lambda v_0)-\frac\delta N S
=\delta^2(\delta K+\varepsilon E)+O_{\mathcal H}(\delta^2\eta^2).
\label{m:eq:25}
\end{equation}

The explicit \(\delta^2\) factor controls paths on which \(\delta\) is arbitrarily smaller than \(\varepsilon\). The second-order shift of the mass sum contributes to \(K\).

A stable frame for the stronger nuisance and amplitude directions consists of \(B\) and

\begin{equation}
\begin{gathered}
\mathsf H e_{T0},\quad\mathsf H e_{D0},\quad g_1,\quad\mathsf H w/\delta,\\
\mathcal R=\frac{g_2/t-g_1-ebg_1/(2N^2)}\delta
-\frac{ea\mathsf H w}{N\delta^2}.
\end{gathered}
\label{m:eq:26}
\end{equation}

where \(e_{T0}=(1,1,0,0,0)/\sqrt2\) and \(e_{D0}=(0,0,1,1,1)/\sqrt3\). The apparent singularities are removable: \(\mathcal R=R+O(\eta)\). The frame tends to independent columns spanning \(W_{1}\)+\(B\). Its projector has an \(O(\eta)\) error uniformly in the ratio \(\varepsilon\)/\(\delta\).

After this elimination and the constant orthogonal rotation \(z_2=(-\lambda u+v_0)/M\), the remaining two-column operator is

\begin{equation}
\begin{gathered}
\delta^2[M\bar C_B-\lambda\mathcal E_B/M,\ \mathcal E_B/M],\\
\mathcal E_B=Q_{W_1+B}(\delta K+\varepsilon E).
\end{gathered}
\label{m:eq:27}
\end{equation}

After division by \(\delta^2\), the C column has error \(O(\eta)\), but the compensated \(E\) column has the stronger error \(O(\eta^2)\). To cancel the \(R\) contribution, we shift the masses by \(O(\delta)\) and the amplitude along \(w\) by \(O(\varepsilon)\). The change of amplitude coordinates tends to the identity, so the amplitude metric is the identity plus \(O(\eta)\).

Projecting the second column in \eqref{m:eq:27} off the first leaves \((\delta k_B+\varepsilon j_B)/M\) to the required order. Independence in \eqref{m:eq:20} makes its norm bounded below by a positive constant times \(\eta\). The structured remainder is one order smaller. Schur complements therefore give both the upper and lower bounds for \(\sigma_4\) and \(\sigma_5\), including their relative errors.

For \(\sigma_3\), first quotient by \(B+\operatorname{span}\{\mathsf H e_{T0},\mathsf H e_{D0},g_1\}\). Let \(f_{B,\delta}\) and \(r_{B,\delta,e}\) be the images of \(\mathsf H w/\delta\) and \(\mathcal R\). The remaining mass direction is exactly \(e(a/N)f_{B,\delta}+\delta r_{B,\delta,e}\). The \(w\) residual norm is consequently

\begin{equation}
\delta^2\frac{\|f_{B,\delta}\wedge r_{B,\delta,e}\|}
{\|e(a/N)f_{B,\delta}+\delta r_{B,\delta,e}\|}.
\label{m:eq:28}
\end{equation}

The wedge norm is the square root of a two-vector Gram determinant. Its factors converge to \(f_B\) and \(r_B\); their independence bounds the denominator by constants times \(\eta\). The other two weak columns are smaller by factors tending to zero. Equation \eqref{m:eq:28} proves the first formula in \eqref{m:eq:21}, retaining the exact \(\delta\)-squared factor on extreme paths. Setting \(\varepsilon\) to zero gives Theorem 1 under its seven-function assumption.

\subsection{Generic and known-mass limits}\label{m:sec:B.1}

For invertible \(L\), write \(G=[T_1,D_{10}]L+\delta G_1+O(\delta^2)\), with

\begin{equation}
\begin{gathered}
G_1=[T_2,D_{20},D_{11}]\mathsf C,\\
\mathsf C=\frac12\begin{pmatrix}-a_1&a_2\\-b_1&b_2\\c-2q_{11}&2q_{22}-c\end{pmatrix}.
\end{gathered}
\label{m:eq:C1}
\end{equation}

In the orthonormal odd coordinates \((-1,1,0,0,0)/\sqrt2\) and \((0,0,-1,0,1)/\sqrt2\), their linear pieces are removed by \(\delta G L^{-1}\operatorname{diag}(1/\sqrt2,\sqrt2)\). Together with \(v_{0}\) the quadratic block is

\begin{equation}
\begin{gathered}
\mathcal Q\left[-G_1L^{-1}\begin{pmatrix}1/\sqrt2&0\\0&\sqrt2\end{pmatrix},\frac{D_{11}}{\sqrt6}\right],\\
\mathcal Q=Q_{B+\operatorname{span}\{T,D,T_1,D_{10}\}}.
\end{gathered}
\label{m:eq:C2}
\end{equation}

Its three coefficient columns in the \((T_2,D_{20},D_{11})\) frame have determinant \(-1/(4\sqrt6)\). Independence of these seven shapes and derivatives modulo \(B\) therefore gives three positive quadratic singular coefficients. The change of amplitude coordinates tends to the identity, preserving the limiting metric. For known masses the corresponding orthogonal expansion yields two constant columns, two independent linear columns, and the quadratic \(D_{11}\) quotient, establishing the first row of Table~\ref{m:tab:1}.

\subsection{Extension to a continuous triangle band}\label{m:sec:B.2}

The Taylor identity \eqref{m:eq:25} holds in \(C(\Omega)\): its algebra uses mass derivatives and \(D\) symmetry, with no isosceles identity, and uniform mass analyticity bounds the remainder. The trial amplitude vector has norm \(M+O(\varepsilon)\). Its mass compensation is

\begin{equation}
\begin{gathered}
\Delta\mu_{\rm trial}=-\frac{\delta}{2N}(1,t^{-1}),\\
v_{\rm trial}=u_e+\lambda v_0.
\end{gathered}
\label{m:eq:E2}
\end{equation}

The two shifts in \eqref{m:eq:E2} apply to every momentum. A fixed bounded observation maps the uniform remainder to a Hilbert-norm remainder. Projection off its mass and contact columns removes S and is a contraction. Division by the trial amplitude norm proves Proposition 3. This argument supplies only the upper bound, so it remains valid if the observation destroys independence.

For the matching lower bound in the two-dimensional norm, suppose a linear combination of the eight exchange functions and two contacts vanishes almost everywhere. They are continuous. A nonzero interior value would imply a neighbourhood of positive measure where the combination is nonzero, a contradiction. It therefore vanishes in the interior and extends continuously to the isosceles boundary. The sufficient nonanalytic slice criterion then forces all coefficients to vanish. This finite-dimensional continuity argument avoids taking the trace of an arbitrary $L^2$ function. Theorem 2 applies in the resulting Hilbert space.

The coefficient loss due to fitting the two contacts can be written explicitly.

In the notation of Sec.~\ref{m:sec:3.3},

\begin{equation}
\mathsf H^*Q_{G+B}\mathsf H\preceq\mathsf H^*Q_G\mathsf H,
\label{m:eq:30}
\end{equation}

so every ordered amplitude singular value can only decrease. The fit subtracts a positive semidefinite term from the Gram matrix. For \(X=[Q_{W_2}K,Q_{W_2}E]\) and \(\widetilde B=Q_{W_2}[C_t,C_s]\),

\begin{equation}
\Gamma_B=X^*X-X^*\widetilde B(\widetilde B^*\widetilde B)^{-1}\widetilde B^*X.
\label{m:eq:31}
\end{equation}

The subtracted matrix is positive semidefinite of rank at most two. It reduces the coefficient on each fixed ray. Neither the valley position nor its depth relative to the new aligned coefficient is monotone, since both projected vectors change.

\section{Physical nonanalytic independence}\label{m:sec:C}

This criterion uses the relative phase of single and double exchange and the first descendant left after matching their leading oscillations. For any shape \(X\), let \(X_{\rm osc}\) denote its oscillatory part in the squeezed expansion. Then

\[
T_{\rm osc}(\mu;r)=r^{1/2}\operatorname{Re}\sum_{n\ge0}u_n(\mu)r^{2n+i\mu},
\]

\begin{equation}
\begin{split}
D_{\rm osc}(\alpha,\beta;r)=r^{1/2}\operatorname{Re}\sum_{n\ge0}\bigl[&V_n(\alpha,\beta)r^{2n+i\alpha}\\
&+V_n(\beta,\alpha)r^{2n+i\beta}\bigr].
\end{split}
\label{m:eq:B1}
\end{equation}

Set \(u=u_0(m)\) and \(V=V_0(m,m)\), and assume \(\operatorname{Im}(u^*V)\ne0\). Suppressing the common factor \(r^{1/2}\operatorname{Re}[r^{im}(\cdot)]\), the leading coefficients of \(T,D,T_1,D_{10},D_{11}\) are

\begin{equation}
\begin{gathered}
u,\quad 2V,\quad u'+i\log r\,u,\\
V_a+V_b+i\log r\,V,\quad 2V_{ab}+2i\log r\,V_b.
\end{gathered}
\label{m:eq:B2}
\end{equation}

In particular \(D_{11}\) has no quadratic logarithm. The phase condition makes the first four independent and uniquely determines real numbers \(\beta_T\), \(\beta_D\), \(\alpha_T\), \(\alpha_D\) through

\begin{equation}
\begin{gathered}
2V_b=\beta_Tu+\beta_DV,\\
2V_{ab}-\beta_Tu'-\beta_D(V_a+V_b)=\alpha_Tu+2\alpha_DV.
\end{gathered}
\label{m:eq:B3}
\end{equation}

The unique candidate relation with vanishing leading part is \(Z=D_{11}-\alpha_TT-\alpha_DD-\beta_TT_1-\beta_DD_{10}\). Its first descendant is

\[
\begin{split}
Z_{\rm osc}={}&r^{5/2}\operatorname{Re}\{r^{im}(R_0+i\log r\,R_{\log})\}\\
&+O(r^{9/2}(1+|\log r|)).
\end{split}
\]

\begin{equation}
\begin{aligned}
R_{\log}&=2\partial_2V_1-\beta_Tu_1-\beta_DV_1,\\
R_0&=2\partial_1\partial_2V_1-\alpha_Tu_1-2\alpha_DV_1\\
&\quad-\beta_Tu_1'-\beta_D(\partial_1V_1+\partial_2V_1).
\end{aligned}
\label{m:eq:B4}
\end{equation}

If either number in \eqref{m:eq:B4} is nonzero, the five shapes have linearly independent nonanalytic parts. The two additional quadratic-log coefficients of \(T_{2}\) and \(D_{20}\) are proportional to \(u\) and V, giving seven-function independence. The cubic logarithm of \(K\) is proportional to \(a u+bV\ne0\), giving the eighth function. Since a is nonzero, replacing \(T_{2}\) by \(R\) does not change this conclusion. Real analyticity along positive \(r\) transfers this coefficient test to any open fitting window. The proof also applies modulo the contacts: their integer-power series cannot cancel these branches. Their leading coefficients have determinant \(\det\bigl(\begin{smallmatrix}3/4&-2\\-9/8&9/8\end{smallmatrix}\bigr)=-45/32\ne0\). These sufficient rank conditions apply at each mass where the stated coefficients are nonzero.

The sufficient conditions can be tested without fitting any finite-\(r\) shape or singular value. Let \(c_\pm(\alpha)\) denote the coefficients of \(y^{s_\pm}\), \(s_\pm=3/2\pm i\alpha\), in the nonanalytic expansion of the BD solution \(f_\alpha(-iy)\). Define the Euclidean moments

\begin{equation}
\begin{gathered}
\mathcal J_q^\pm(\alpha,\beta)=\int_0^\infty dy\,
y^{s_\pm-2+q}e^{-y}f_\beta(-iy),\\
q=0,2.
\end{gathered}
\label{m:eq:B5}
\end{equation}

Then \(V_0=c_+\mathcal J_0^++(c_-\mathcal J_0^-)^*\) and \(V_1=h[c_+\mathcal J_2^++(c_-\mathcal J_2^-)^*]\), where \(h=[4(1+i\alpha)]^{-1}\). Hard-mass differentiation replaces f by its analytic mass derivative. Soft-mass differentiation acts on the coefficients and introduces \(\pm i\log y\); differentiation of \(V_{1}\) also acts on h. Consequently all quantities in \eqref{m:eq:B3}--\eqref{m:eq:B4}, including the mixed partial derivatives, require only one hard-mass derivative. The two conjugate branches must be retained because the Euclidean hard propagator is generally complex. The single exchange coefficients and their derivatives are evaluated from direct Gamma integrals.

The direct coefficient values are reported in Section~\ref{m:sec:6.1}; arithmetic, integration and moment-reduction comparisons are given in Appendix~\ref{s:sec:S1}.

\section{Moving-basis identities and tree protection}\label{m:sec:D}

Choose a fixed sign branch of the nonzero mixings. The orthogonal matrix with bright and dark columns is

\begin{equation}
\begin{gathered}
\mathsf R=\frac1{\sqrt{1+t}}\begin{pmatrix}1&-\sqrt t\\\sqrt t&1\end{pmatrix},\\
\mathsf R^T\ell\mathsf R=\frac{1}{4F_{\rm EFT}a}
\operatorname{diag}\bigl(b,b-c(1+t^{-1})\bigr).
\end{gathered}
\label{m:eq:H1}
\end{equation}

The amplitude tangent in \eqref{m:eq:38} reads

\begin{equation}
X\theta=\frac1N\begin{pmatrix}
-a\\a\\{[-b+c(1-t^{-1})]/2}\\-c(1-t^{-1})\\{[b+c(1-t^{-1})]/2}
\end{pmatrix}.
\label{m:eq:H2}
\end{equation}

Differentiation of \eqref{m:eq:4}, including the change of the basis, gives \(X\|\rho\|^2=0\) and \(X(\mathsf R^T\ell\mathsf R)=0\). The squared mass matrix is \(9I/4+\mathsf U^2\), where

\begin{equation}
\begin{gathered}
\mathsf U=\mathsf R^T\operatorname{diag}(\mu_1,\mu_2)\mathsf R
=\begin{pmatrix}u_{\mathrm b}&\chi_U\\\chi_U&u_{\mathrm d}\end{pmatrix},\\
u_{\mathrm b,\mathrm d}=m\mathbin{\pm}\frac{t-1}{2(1+t)}\delta,
\qquad\chi_U=\mathsf U_{\rm bd}=\frac{\sqrt t}{1+t}\delta.
\end{gathered}
\label{m:eq:H3}
\end{equation}

The mass insertion in Diagram~\ref{diag:paths} is \(\chi=M^2_{\rm bd}=(\mathsf U^2)_{\rm bd}=2m\chi_U\), since \(u_{\rm b}+u_{\rm d}=2m\). The common tangent gives

\begin{equation}
\begin{gathered}
X\mathsf U=\operatorname{diag}(0,\upsilon),\quad
\upsilon=-\frac{1+t}{2Nt}\delta,\\
X(\mathsf U^2)=\begin{pmatrix}0&\chi_U\upsilon\\\chi_U\upsilon&2u_{\rm d}\upsilon\end{pmatrix}.
\end{gathered}
\label{m:eq:H4}
\end{equation}

Equation~\eqref{m:eq:H4} gives \(X\chi_U=0\) and \(2Xm=\upsilon\). The shift in the mean frequency therefore changes the mass insertion in \eqref{m:eq:39} by
\[
X\chi=2(Xm)\chi_U+2m\,X\chi_U
=\upsilon\chi_U=-\frac{\delta^2}{2N\sqrt t}.
\]
The tangent is to the alignment manifold; it need not follow it under a finite straight displacement. For a bounded misalignment ray, take \(b_2=tb+\varepsilon\) and replace the amplitude part of X by \(u_e+\lambda v_0\) from \eqref{m:eq:25}. Its difference from \eqref{m:eq:H2} is \((0,0,-\varepsilon/(4Nt),0,\varepsilon/(4Nt))\). The source strength and the bright and off-diagonal cubic entries still have zero variation, while

\begin{equation}
X\ell_{\mathrm d}=-\frac{\varepsilon(1+t)}{8F_{\mathrm{EFT}}aNt^2}.
\label{m:eq:H5}
\end{equation}

The mass identities are unchanged. The off-diagonal heavy operator now contains both its mass term and \(\ell_{\mathrm{bd}}p\), with \(\ell_{\mathrm{bd}}=O(\varepsilon)\). Hence \(\mathcal C=O(\eta)\), \(X\mathcal C=O(\delta^2)\), and \(X\mathcal K_{\mathrm d}=O(\eta)\). Equation \eqref{m:eq:40} gives \(O(\delta^2\eta+\eta^3)\), which is cubic for bounded \(\varepsilon/\delta\). The upper bound therefore extends to such rays, although neither the specific coefficient in \eqref{m:eq:21} nor its sharper uniform bound for \(|\delta|\ll|\varepsilon|\) follows for arbitrary higher-tree additions.

The Gaussian elimination in \eqref{m:eq:40} is on the closed time contour, including the common final-field trace. Its inverse carries all SK components, not just the retarded or same-branch propagator. Completing the square in the dark field gives the Schur complement and a determinant; completing the square in the bright field gives the nonlocal source term. The source term generates tree vertices. The determinants contain closed heavy loops and are excluded from Proposition 4. Keeping the contour and its boundary prescription avoids discarding the homogeneous information that contributes to physical collider signals \cite{ref54,ref55}.

At fixed tree order and on a compact momentum domain, the mass-regularity assumption means that differentiating these contour kernels and forming the required light correlators gives finite, uniform coefficient functions near the positive reference mass. Equation \eqref{m:eq:40} then supplies the cubic order coefficient by coefficient. For a quadratic resummation, require the resummed response to remain stable and mass regular.

A matching positive cubic coefficient at sufficiently weak mixing follows under analytic dependence on the mixing strength. Stabilize the actual nuisance columns as \([g_1,(g_2/t-g_1)/\delta,B]\). Their rank at zero gap persists from the leading calculation. At coincidence, the light tree bispectrum depends on only two bright invariants, so three amplitude directions vanish. They may be chosen as \(w\), \(v_{0}\), and \(u+\lambda v_0\). After fitting the masses and contacts, the first column is \(O(\delta)\) because its response vanishes at coincidence. The second changes only the dark cubic eigenvalue and requires two mass insertions, giving \(O(\delta^2)\). Equation~\eqref{m:eq:40} gives \(O(\delta^3)\) for the third. Together with the two strong columns, divide by these powers to obtain a stable coefficient frame. Its Gram determinant is positive at leading mixing by Theorem 1, and remains positive in a sufficiently weak analytic neighbourhood. The resulting powers are still (1,2,3), with perturbed coefficients.

\section{Fitting masses and contacts with the heavy triangle}\label{m:sec:E}

Use \eqref{m:eq:41} and let \(L_j=\partial_m^jL(m)\). The factor in \eqref{m:eq:42} follows from \(2\ell_{ii}=g^2q_{ii}/a_i\); three cubic vertices give \(g^6(q_{ii}/a_i)^3\). Dividing by \(g^4\) leaves \(\eta=g^2\). We match the cubic vertex to the single-species calculation, which includes the triangle's vertex and Wick multiplicities. At \(\ell_{12}=0\), a flavour trace \(\ell_{ij}\ell_{jk}\ell_{ki}\) has no term linear in the off-diagonal entry, including at unequal masses. This proves that the local reduction includes the free mixed-amplitude direction.

Set \(F_1=T_1+2hD_{10}\) and \(\kappa=3\eta h^2/a\). At zero gap the two response matrices are

\begin{equation}
\begin{gathered}
G_0=(aF_1+\eta h^3L_1,\;taF_1+\eta h^3L_1),\\
H_0=\bigl(T-\kappa hL,\;T-\kappa hL/t,\\
 D+\kappa L,\;D,\;D+\kappa L/t\bigr).
\end{gathered}
\label{m:eq:I1}
\end{equation}

For \(\eta h\ne0\) and \(t\ne1\), the mass span is \(\operatorname{span}(F_1,L_1)\). Assume the eight functions in \(Z_1\) of \eqref{m:eq:44} are independent. The zeroth-order amplitude quotient then has rank three and kernel spanned by the unit \(u\) in Section~\ref{m:sec:5.1} and \(v=(0,0,1,t-1,-t)^T\). Let \(v_\perp=v-u(u^Tv)\). The order-\(\delta\) response of \(v\) is \(-(1+t)D_{10}-\kappa L_1\); its loop part is a mass nuisance. The first weak coefficient is therefore

\begin{equation}
\begin{gathered}
c_{1,\triangle}=\frac{1+t}{\|v_\perp\|}\|Q_{Z_0}D_{10}\|,\\
Z_0=\operatorname{span}(T,D,L,F_1,L_1,C_t,C_s).
\end{gathered}
\label{m:eq:I2}
\end{equation}

The loop amplitude response of \(u\) vanishes exactly because its variations preserve both diagonal coupling ratios. Its tree response is \(\delta aF_1/N+O(\delta^3)\). The compensating mass vector \(\delta(-1,1)^T/[N(1-t)]\) cancels this term. Define \(R=T_2+2h(D_{20}+D_{11})\). The first gap derivative of the two mass columns is

\begin{equation}
G_1=\left(-\frac a2R-\frac{\eta h^3}{2}L_2,\;
\frac{ta}{2}R+\frac{\eta h^3}{2}L_2\right).
\label{m:eq:I3}
\end{equation}

The quadratic residual is

\begin{equation}
\begin{gathered}
c_{2,\triangle}=\left\|Q_{Z_1}\left[
\frac{a(1+t)\mathcal R_\triangle}{2N(1-t)}+\frac{\eta h^3L_2}{N(1-t)}\right]\right\|,\\
\mathcal R_\triangle=T_2+2h(D_{20}+D_{11}),\\
Z_1=\operatorname{span}(T,D,T_1,D_{10},L,L_1,C_t,C_s).
\end{gathered}
\label{m:eq:44}
\end{equation}

Multiplying \eqref{m:eq:I3} by the first-order mass displacement gives the trial quadratic vector in \eqref{m:eq:44}. At first order \(u\) needs no bright-amplitude correction. At second order, the remaining mass shifts and strong amplitude corrections, together with the contacts, span \(G_0,H_0,B\). Changing the amplitude along the other null direction by \(O(\delta)\) adds its first-order response to this span at quadratic order. Their combined span is exactly \(Z_1\). Minimizing over these corrections gives \eqref{m:eq:44}. Since the successive kernel dimensions are two and one, this calculation determines the last singular value.

For an explicit nonzero witness, the leading isosceles signal in the convention of \eqref{m:eq:42} is \cite{ref56}

\begin{equation}
\begin{gathered}
L_{\rm sig}(\mu,r)=\frac{r^2}{512\pi}
\operatorname{Re}\left[\mathcal C(\mu)(r/4)^{2i\mu}\right],\\
\mathcal C(\mu)=\operatorname{sech}(\pi\mu)\frac{2+i\mu}{3+2i\mu}\\
\times\frac{\Gamma(3/2+i\mu)^2\Gamma(-i\mu)}{\Gamma(2+i\mu)}.
\end{gathered}
\label{m:eq:I4}
\end{equation}

Gamma functions have no zeros, and the remaining factors are nonzero for real \(\mu>0\). At \(m=1.5\), direct evaluation gives \(\mathcal C=(1.49238643356\times10^{-5})+i(5.52157482343\times10^{-4})\). The \(L_2\) term in \eqref{m:eq:44} has a nonzero \(r^{2+2im}\log^2(r/4)\) coefficient. In contrast, \(L,L_1\) have at most one logarithm at this branch, the tree terms have frequency \(m\), and the contacts are analytic. Hence the quadratic vector cannot be in \(Z_1\). The nonzero tree phase determinant in Appendix~\ref{m:sec:C} gives the independence of \(T,D,T_1,D_{10}\): leading logarithms first fix the two derivative coefficients, and the remaining leading phases fix the undifferentiated coefficients. The separate loop frequency and its logarithm, together with the independent analytic contacts, then establish the needed eight-function independence. Analytic continuation from an open squeezed interval transfers the argument to the chosen norm.

\subsection{Stability of the fit under further mixing}\label{m:sec:E.1}

The tree and loop contributions must share the same mass compensation, including when further mixing insertions are retained. We prove this for the diagonal baseline of Proposition 5, with \(a,t>0\), \(t\ne1\), \(h\ne0\), and \(\mu_{1,2}=m\mp\delta/2>0\). Use the physical normalization \eqref{m:eq:46}, \(\eta=g^2\), a fixed renormalized background, and contact baselines \(g_t,g_s=O(g^4)\), including zero. Consider any fixed consistent perturbative completion through at least order \(g^6\), whose coefficient functions are mass regular on the fixed momentum domain. In normalized units it has the form

\begin{equation}
S_\eta=\mathcal T_0+\eta\bigl(\mathcal T_1+\mathcal L_0\bigr)+O(\eta^2),
\label{m:eq:I5}
\end{equation}

where \(\mathcal T_1\) includes the extra-mixing trees and \(\mathcal L_0\) is the heavy triangle with its coupling dependence. This includes all connected one-loop bispectrum topologies at order \(g^6\). A one-loop cubic graph has three cubic vertices. All three must be \(\sigma^2p\) vertices to contribute at this order. Replacing one by a \(\sigma\phi^2\) vertex requires an additional mixing by heavy-field parity; a light contact or further mixing likewise raises the order. Tadpoles are removed by the fixed-background condition. This argument applies at each fixed perturbative order.

At order \(g^6\) we include trees with another pair of mixing insertions, including insertions on the light contact response. Mass, field and vertex subtractions fix the renormalized parameters in the displayed operators. We fit the two contact amplitudes and hold other finite analytic shapes at their matched values. Matching must preserve the Gaussian heavy sector at tree level, covariance under heavy field rotations and smooth dependence on the mass matrix. The tree at order \(g^4\) then depends only on bright parameters at coincidence. At order \(g^6\), the dark triangle response in \eqref{m:eq:I9} must remain independent, and the projected coefficient in \eqref{m:eq:I10} must be positive. Additional dark sources, heavy self-interactions or freely fitted operators require a separate rank test.

Let \(O\) rotate to the instantaneous bright and dark directions. Define invariant coordinates

\begin{equation}
\begin{gathered}
O=\frac1{\sqrt{a_1+a_2}}\begin{pmatrix}\sqrt{a_1}&-\sqrt{a_2}\\\sqrt{a_2}&\sqrt{a_1}\end{pmatrix},\\
A=a_1+a_2,\qquad V=\frac{2}{g^2}O^T\ell O
=\begin{pmatrix}\beta_{\rm b}&\xi\\\xi&\beta_{\rm d}\end{pmatrix},\\
P=O^T\operatorname{diag}(M_1^2,M_2^2)O
=\begin{pmatrix}P_{\rm b}&\chi\\\chi&P_{\rm d}\end{pmatrix}.
\end{gathered}
\label{m:eq:I6}
\end{equation}

At the baseline, \(V=hI\) and \(\chi=2m\sqrt t\,\delta/(1+t)\). Dark reflection leaves every pure-light response invariant under \((\xi,\chi)\mapsto(-\xi,-\chi)\). Consequently \(S_\eta\) is even in \(\chi\) at \(\xi=0\), for trees and closed loops alike.

Keep the unit amplitude component \(Y\theta=u=(-a,a,-ha,0,ha)^T/N\), where \(N=a\sqrt{2(1+h^2)}\), but choose the common mass component

\begin{equation}
Y\mu_1=-\frac{m\delta}{N(1-t)\mu_1},\qquad
Y\mu_2=\frac{m\delta}{N(1-t)\mu_2}.
\label{m:eq:I7}
\end{equation}

Differentiating before restricting to the baseline gives the exact identities

\begin{equation}
\begin{gathered}
YA=0,\quad YV=0,\quad YP_{\rm b}=YP_{\rm d}=0,\\
Y\chi=\frac{m(1+t)\delta}{N\sqrt t(1-t)}.
\end{gathered}
\label{m:eq:I8}
\end{equation}

The mass compensation exists because the Jacobian of \((P_{\rm b},P_{\rm d})\) with respect to \((\mu_1,\mu_2)\) has determinant \(4\mu_1\mu_2(1-t)/(1+t)\). Since \(\partial_\chi S_\eta=O(\chi)\), \eqref{m:eq:I8} gives \(YS_\eta=O(\delta^2)\) before contact projection. Thus further mixing cannot introduce a linear response in the last weak direction. Its first-order mass displacement is precisely the loop compensation in Appendix~\ref{m:sec:E}; its difference from the old tree compensation is \(\delta(1+t)(-t,1)^T/[2Nt(1-t)]\), which leaves the tree shape unchanged at equal masses.

For a lower bound we must show which responses remain independent as the masses coincide. At \(\delta=0\), \(\xi=\chi=0\), every pure-light tree is independent of \(\beta_{\rm d}\) and \(P_{\rm d}\). Its leading term is \(A(T+\beta_{\rm b}D)\). The triangle supplies \(\eta[\beta_{\rm b}^3L(\sqrt{P_{\rm b}-9/4})+\beta_{\rm d}^3L(\sqrt{P_{\rm d}-9/4})]\). For each fitted contact coefficient, let \(C_i^{(\eta)}\) denote the derivative of the full perturbative shape with respect to that coefficient, normalized to give \(C_i\) at leading order (\(i=t,s\)). A pair of mixing insertions first corrects this derivative at relative order \(g^2=\eta\). Thus \(C_i^{(\eta)}=C_i+O(\eta)\) under the regularity assumptions above. The three amplitude, two mass and two contact responses form the matrix

\begin{equation}
\mathcal F_\eta^{(0)}=
\left(S_A,S_{\beta_{\rm b}},\eta^{-1}S_{\beta_{\rm d}},
S_{P_{\rm b}},\eta^{-1}S_{P_{\rm d}},C_t^{(\eta)},C_s^{(\eta)}\right).
\label{m:eq:I9}
\end{equation}

Its limit is regular, has full rank and is equivalent by constant column operations to \(Z_0\) in \eqref{m:eq:I2}. Indeed its five response columns tend respectively to \(T+hD\), \(a(1+t)D\), \(3h^2L\), \(a(1+t)F_1/(2m)\), and \(h^3L_1/(2m)\). Extra-mixing trees contribute no inverse-\(\eta\) term because their two dark derivatives vanish exactly at coincidence. The Jacobian of \((A,\beta_{\rm b},\beta_{\rm d})\) with respect to the five amplitudes has rank three and kernel \(\operatorname{span}(u,v)\). These facts prove the zero-gap rank three after the common mass/contact fit for sufficiently small positive \(\eta\).

The first-order response of \(v\) tends to \(-(1+t)D_{10}\) modulo \(Z_0\). Projecting out \(Z_0\) leaves a nonzero residual, so one singular value is linear in the mass gap. Equation \eqref{m:eq:I8} keeps \(u\) in the remaining kernel. Adjoining the stabilized \(v\) response to \eqref{m:eq:I9} gives a regular eight-column frame \(\mathcal F_\eta\) whose limit spans \(Z_1\). The quadratic residual generated by \eqref{m:eq:I7}, projected off this frame, has norm equal to the final singular coefficient. By the leading calculation in \eqref{m:eq:I3},

\begin{equation}
\begin{gathered}
c_2(\eta)=c_{20}+O(\eta),\\
c_{20}=\left|\frac{a(1+t)}{2N(1-t)}\right|
\left\|Q_{Z_1}\mathcal R_\triangle\right\|>0,\\
\mathcal R_\triangle=T_2+2h(D_{20}+D_{11}).
\end{gathered}
\label{m:eq:I10}
\end{equation}

At the tree frequency \(m\), the coefficient of \(\log^2 r\) in \eqref{m:eq:I10} is proportional to \(-(u_{\rm ph}+2hV_{\rm ph})\). Here \(u_{\rm ph}\) is the leading single exchange coefficient and \(V_{\rm ph}\) is the coefficient of one soft branch of double exchange (Appendix~\ref{m:sec:C}). The diagonal \(D\) coefficient is \(2V_{\rm ph}\). The phase determinant \(\operatorname{Im}(u_{\rm ph}^*V_{\rm ph})\ne0\) in Appendix~\ref{m:sec:C} makes this coefficient nonzero. The tree functions in \(Z_1\) have at most one logarithm at this branch, the loop functions have frequency 2m, and the contacts are analytic. They cannot cancel it. This argument also applies when the triangle includes its analytic background and higher squeezed descendants, provided its nonzero 2m branch is retained.

The \(O(\eta)\) corrections to the contact columns enter the bound on \(\|\mathcal F_\eta-\mathcal F_0\|\) below. Choose the above smooth frame and a quadratic response \(W_\eta\) before projection, so \(c_2(\eta)=\|Q_{\mathcal F_\eta}W_\eta\|\). If \(s=\sigma_{\min}(\mathcal F_0)>0\), \(\|\mathcal F_\eta-\mathcal F_0\|\le C_F\eta\), and \(\|W_\eta-W_0\|\le C_W\eta\), then for \(C_F\eta<s/2\) a subspace perturbation bound gives

\begin{equation}
|c_2(\eta)-c_{20}|
\le\eta\left(C_W+\frac{4C_F\|W_0\|}{s}\right).
\label{m:eq:I11}
\end{equation}

Choosing the right-hand side smaller than \(c_{20}/2\) preserves positivity. Together with the zero- and first-order ranks this establishes \((0,0,0,1,2)\) for each sufficiently small fixed positive \(\eta\). The constants depend on the chosen perturbative completion. A stable analytic resummation obeying the same regularity and decoupling properties admits the same argument. The limits are ordered: first \(\delta\to0\) at fixed \(\eta>0\), then \(\eta\to0^+\). Setting \(\eta=0\) from the start removes the dark loop mass response and recovers the cubic tree law, so the quadratic asymptotic range need not be uniform in \(\eta\).

\subsection{Which aligned couplings admit quadratic lifting?}\label{m:sec:aligned-loop}

{The following test uses derivatives of the summed shape \(S\), including the triangle with its physical weight. In \eqref{m:eq:I6} let the mixing angle be \(\alpha=\arctan\sqrt t\). The five amplitude coordinates \((A,\beta_{\rm b},\beta_{\rm d},\xi,\alpha)\) are regular for nonzero mixings, also when the cubic eigenvalues coincide. Here \(\xi=V_{\rm bd}\) denotes the off-diagonal vertex. Evaluate the following nine shapes at \(\xi=\chi=0\) and \(P_{\rm b}=P_{\rm d}=9/4+m^2\), differentiating the independent entries of \(V,P\) before imposing these values:
\[
\begin{gathered}
\mathcal F=(C_t,C_s,S_A,S_{\beta_{\rm b}},S_{\beta_{\rm d}},
                 S_{P_{\rm b}},S_{P_{\rm d}}),\\
U=S_{\xi\chi},\qquad W=S_{\chi\chi}.
\end{gathered}
\]
For \(t\ne1\), the following conditions suffice for orders \((0,0,0,1,2)\). The seven columns in \(\mathcal F\) must be independent. Projecting \(U\) off \(\mathcal F\) must leave a nonzero residual. Projecting \(W\) off both \(\mathcal F\) and \(U\) must also leave a nonzero residual. At coincidence the dark vertex and mass derivatives are proportional to \(3\eta\beta_{\rm d}^2 L\) and \(\eta\beta_{\rm d}^3L_1/(2m)\), respectively. The projection conditions determine whether independent changes in shape survive the common fit.

Indeed, put \(\Delta=M_2^2-M_1^2=2m\delta\). Then \(P_{\rm d}-P_{\rm b}=\Delta\cos 2\alpha\) and \(\chi=\Delta\sin 2\alpha/2\). For \(\cos 2\alpha\ne0\), the mass fit can hold both diagonal entries fixed as the angle changes. The resulting angular derivative is \((\Delta/\cos 2\alpha)S_\chi\). Dark reflection sends \((\xi,\chi)\) to \((-\xi,-\chi)\), so on the aligned path \(S_\xi/\chi\to U\) and \(S_\chi/\chi\to W\). The two actual mass columns, reparametrized by the diagonal entries, tend to \(S_{P_{\rm b}},S_{P_{\rm d}}\), since \(S_\chi\to0\). After projection, the vertex and angle columns therefore start at orders one and two respectively. Dividing them by \(\chi\) and \(\Delta\chi/\cos 2\alpha\) yields the two limiting projections stated above. At \eqref{m:eq:41} the full rank follows from Proposition~5 under its hypotheses. With regular mass and coupling derivatives it persists locally on the aligned manifold by continuity of the Gram determinant. Further from that baseline the derivatives include mixed-species triangles.

At \(t=1\), the mass coordinates are instead \(P_c=(P_{\rm b}+P_{\rm d})/2\) and \(\chi=\Delta/2\). The two nuisance columns, with the second divided by \(\chi\), tend to \(S_{P_{\rm b}}+S_{P_{\rm d}}\) and \(W\). The angle derivative at fixed masses is \(2\chi(S_{P_{\rm b}}-S_{P_{\rm d}})\), while the vertex derivative still starts at \(\chi U\). Under the same nine-shape independence condition, the difference of diagonal responses and \(U\) both survive projection. The resulting orders are \((0,0,0,1,1)\). As a check, keeping \(A=1.5\), \(h=0.9\), \(m=1.5\) and \(\eta=0.01\) fixed, the corrected triangle template gives slopes \(1.000000\) for both weak modes between \(\delta=10^{-13}\) and \(5\times10^{-14}\) at equal mixing. Independence at coincidence depends on these invariant parameters and the measurement, not on the orientation of the coincident mass eigenvectors.

At \(\beta_{\rm d}=0\), the determinant argument in Sec.~\ref{m:sec:5.1} gives a cubic upper bound along \(X\) even though the fit allows displacements in \(\beta_{\rm d}\). For the tree plus the selected triangle one also obtains a matching lower bound if the tree ranks of Theorem~1 hold and the loop is sufficiently weak. At coincidence the mass columns still have the tree ratio \(1:t\), so their difference can be divided by \(\delta\) as in Appendix~\ref{m:sec:D}. The \(\xi\) column is \(O(\delta)\) by reflection. A single variation of \(\beta_{\rm d}\) inserts a dark vertex into an otherwise bright triangle and requires two off-diagonal propagations, giving \(O(\delta^2)\), as for the tree. The two columns just described and \(X\) are independent modulo the two bright amplitudes. Fit both masses and both contacts, and divide each residual column by its corresponding power of the gap, \(\delta,\delta^2,\delta^3\). At zero loop strength the limiting Gram determinant is positive by Theorem~1. It stays positive for sufficiently small loop strength by continuity. Thus this cubic minimum is distinct from the quadratic example with \(h\ne0\).}

\section{Derivation of the first triangle descendant}\label{m:sec:F}

This appendix derives \eqref{m:eq:45} for the mass-dependent nonanalytic signal. The starting cut integral is Eq. \(\text{(13)}\) of \cite{ref56}. Label the hard endpoints of the two soft lines by \(s_1,s_3\), their soft endpoints by \(s_2,s_4\), and the remaining hard-line power by \(c=s_5+s_6\). For one sign of the clock, put

\begin{equation}
\begin{gathered}
s_1=-z/2-n_1,\quad s_3=-z/2-n_3,\\
N=n_1+n_3,\quad S=s_2+s_4,\quad z=i\mu.
\end{gathered}
\label{m:eq:J1}
\end{equation}

Let \(a=s_1+s_2\), \(b_s=s_3+s_4\), reserving b for the coefficient in \eqref{m:eq:45}. Up to the common leading spatial prefactor, the soft loop term of order j is \cite{ref57}

\begin{equation}
\begin{gathered}
\frac{(-1)^j r^{2j}\Gamma(a+b_s-3/2-j)}{j!\,\Gamma(3+2j-a-b_s)}\\
\times\frac{\Gamma(3/2+j-a)\Gamma(3/2+j-b_s)}{\Gamma(a)\Gamma(b_s)}\\
\times(c)_j(3-a-b_s-c)_j.
\end{gathered}
\label{m:eq:J2}
\end{equation}

The first correction includes \((N,j)=(1,0)\), \((0,1)\), and the second-order hard-leg deformation of \((0,0)\). Both choices of the shifted hard endpoint contribute. Mixed-sign spectral choices vanish for the physical soft-vertex power \(p=-2\).

The hard spatial branch must also be included. With \(t=a+b_s-3/2\), its collective pole at \(t=1\) is shared with the soft \(j=1\) term. Removing the common factor \(K^{-2c-2}/(4\pi)^{3/2}\), the residues are

\begin{equation}
\begin{aligned}
\operatorname{Res}_{t=1}\mathbb L_{\rm soft}^{(1)}&=\frac{c(c-1/2)}{\Gamma(5/2)},\\
\operatorname{Res}_{t=1}\mathbb L_{\rm hard}^{(0)}&=-\frac{c(c-1/2)}{\Gamma(5/2)}.
\end{aligned}
\label{m:eq:J3}
\end{equation}

Their sum is independent of which side of the common contour carries this pole. Assigning it to the soft term, with \(1<\operatorname{Re}t<2\), includes the first hard-region collective contribution in \eqref{m:eq:J2}. Remaining hard collective poles enter at higher order. This contour transfer is necessary: expanding only the soft branch on the original contour would omit a term of the same order. The expressions are first defined in a convergence domain and then continued with the BD prescription.

The \(s_2-s_4\) integration at leading order gives \(U_0=\Gamma(3/2+z)^2/\Gamma(3+2z)\). After duplication of the soft time Gamma function, the physical folded limit is Barnes' first lemma,

\begin{equation}
\begin{gathered}
\mathcal B(A,B;C,D)=\frac{\Gamma(A+C)\Gamma(A+D)}{\Gamma(A+B+C+D)}\\
\times\Gamma(B+C)\Gamma(B+D).
\end{gathered}
\label{m:eq:J4}
\end{equation}

It represents the contour integral of \(\Gamma(s+A)\Gamma(s+B)\Gamma(C-s)\Gamma(D-s)\). At \(p=-2\), take \(C=1,D=3/2\), \(A_0=-z-3/2\) and \(A_1=A_0-1\). Then

\begin{equation}
\begin{gathered}
\mathcal B(A_1,z;1,3/2)=0,\\
\mathcal B(A_1,z+1;1,3/2)=\mathcal B(A_0,z;1,3/2).
\end{gathered}
\label{m:eq:J5}
\end{equation}

Each of the two soft-vertex residue families diverges in the folded limit. Summing them before taking this limit gives the zero of the inverse Gamma function. For a single shifted hard endpoint, the inner integral gives \(U_0/2\) times \(\alpha(S+z)-(1+z)\), where \(\alpha=(5/2+z)/(4+2z)\). Its folded ratio to the leading integral is \(\alpha/2\). For the spatial \(j=1\) term, the inner prefactor ratio is \(u=(3/2+z)/[4(2+z)]\) and the insertion is \(c(3+z-S-c)\). Equation \eqref{m:eq:J5} retains only its term linear in \(S+z\).

The hard seed contains all four remaining SK branches and has powers \(p_1=p_2=-1/2+z\). Normalize its folded derivatives as \(A_h=I_1/I\), \(B_h=I_{11}/I\), \(C_h=I_{12}/I\). The bootstrap equation \cite{ref27}, including its time-ordering source, gives

\begin{equation}
\begin{gathered}
R_h=-\frac{(1+z)(3/2+z)(3+2z)}{2+z},\\
A_h=\frac{4+4z-R_h}{5+2z},\\
B_h=\frac{(-5+2z)A_h-(2+z)R_h}{7+2z},\\
C_h=\frac{(4+4z)A_h-(2+z)R_h}{5+2z}.
\end{gathered}
\label{m:eq:J6}
\end{equation}

For the dimensionful hard seed, insertion of \(c=-P\partial_P/2\) has normalized value \(\bar c=2+z-A_h=(z+3)/[2(z+2)]\). The shifted endpoint seed obeys \(I^{p+2,p}/I=-(B_h+2A_h)\). The two shifted endpoints and the spatial term therefore yield

\begin{equation}
\begin{gathered}
b_{\rm end}=\frac{(z+3)(2z+3)(2z+5)}{32(z+2)^2},\\
b_{\rm spatial}=\frac{(z+3)(2z+3)}{16(z+2)^2}.
\end{gathered}
\label{m:eq:J7}
\end{equation}

whose sum is b in \eqref{m:eq:45}. Before folding, taking the nonlocal residue \(S=-z\) reproduces separately the four-point coefficients in Eqs. (121) and (127) of \cite{ref57}, checking the relative soft factors.

The non-isosceles term follows from the leading spatial Feynman parameter \(v\), whose beta weights are \((3/2-b_s,3/2-a)\). For \(w=2v-1\),

\begin{equation}
\begin{gathered}
\langle w\rangle=\frac{a-b_s}{3-a-b_s},\\
\langle w^2\rangle=\frac{(a-b_s)^2+3-a-b_s}{(3-a-b_s)(4-a-b_s)}.
\end{gathered}
\label{m:eq:J8}
\end{equation}

The inner Barnes integration at fixed S sets the first moment to zero and the second to \(1/(4+2z)\). Expanding \([v k_1^2+(1-v)k_2^2]^{-c}\) supplies \([\overline{c^2}-(1+z)\bar c]/(2+z)\), where \(\overline{c^2}=(4+2z)^2/4+(1/2-4-2z)A_h+(B_h+C_h)/2\). The hard external-energy deformation supplies \(2A_h+B_h-C_h\). {Their sum gives \(d(z)\) for the reduced integral \(\mathcal T^{p=-2}\). Odd terms vanish by hard-leg exchange symmetry. For unequal hard legs, Eq.~(8) of \cite{ref56} gives the exact identity
\[
 B=-\frac{\mathcal T^{p=-2}}{8kk_1k_2},\qquad
 L=(kk_1k_2)^2B=-\frac{kk_1k_2}{8}\mathcal T^{p=-2}.
\]
At fixed \(k,K\), the shape thus contains one factor \(k_1k_2/K^2=1-\epsilon^2\). The prefactor in \eqref{m:eq:45} extracts two such factors. Its remaining bracket is consequently
\[
 \frac{1+b(z)r^2+d(z)\epsilon^2+O(r^4)}{1-\epsilon^2}
 =1+b(z)r^2+[1+d(z)]\epsilon^2+O(r^4)
\]
at fixed \(\xi\).}

\section{Numerical methods and physical coefficient checks}\label{s:sec:S1}

\paragraph{Computational assistance.}
Under the author's direction, OpenAI Codex assisted with analytic derivations, integral and mass-derivative routines, projection and plotting code, literature searches, and manuscript drafting and editing. The checks below compare symbolic identities, separate finite-gap and confluent evaluations, and arithmetic and integration refinements. Figures were generated with Python and Matplotlib from the supplied numerical records. The supplied code, caches and records specify the computations underlying the reported results.

The tree shapes are evaluated by rotating the physical BD mixed-propagator integrals to a Euclidean contour. Analytic mass derivatives act on the propagator coefficients before integration. Direct finite-gap calculations instead evaluate the kernels at the actual masses. We store the sampled derivatives at equal masses in double precision. Their accuracy limits the subsequent projection, which uses higher precision. The changes under numerical refinement measure stability.

\subsection{Kernel normalization and finite-gap settings}\label{s:sec:S1.1}

Independent normalization checks fix the physical kernel convention. At \(\mu\)=1, four Euclidean points \(y=0.1,0.4,1,3\) agree with the hypergeometric mixed propagator of \cite{ref8}, Eq. (106), after the fixed conversion \(f=2D_+\), with recorded maximum relative discrepancy \(1.44\times10^{-69}\). A separate BD transfer-integral comparison records a discrepancy \(1.24\times10^{-38}\) (\path{kernel_propagator_checks.json}). For the leading single-exchange coefficient, the ratio to \cite{ref1}, Eq. (5.18), is the same real constant \ensuremath{-}4 at \(\mu=0.7,1,2\); the largest recorded imaginary part is \(5.44\times10^{-41}\) (\path{theory_se_phase_check.json}). These checks fix the mixed-propagator boundary prescription and leading single-exchange phase convention. The calculations from derivatives at coincidence and from shapes at distinct masses in Sec.~\ref{m:sec:6} use separate evaluations of this shared physical kernel.

At the tested mean, the phase and descendant coefficients in Appendix~\ref{s:sec:S1.2} test the independence criterion of Appendix~\ref{m:sec:C} directly. For the isosceles test in Fig.~\ref{m:fig:1}, the principal finite gaps are \(10^{-7}\) and \(5\times10^{-8}\). The calculation uses 55-digit arithmetic, 48 outer Gauss nodes in log \(r\), and 24 Gauss nodes per log-y segment of width at most two, over \(e^{-80}\le y\le25\). A refinement uses 65 digits, 64 outer nodes, 32 inner nodes per segment, and \(e^{-90}\le y\le30\).

For the two-dimensional finite-gap tests (Figs.~\ref{m:fig:2} and~\ref{m:fig:3}, Table~\ref{m:tab:2}), the base calculation uses 55 digits, a \(20\times3\) Gauss grid in \((\log r,\xi)\), and 20 nodes per interval in \(\log y\). The refined calculation uses 65 digits, a \(24\times5\) grid and 24 nodes per interval. The intervals in \(\log y\) have width at most two in both cases. The integration ranges are \([e^{-75},25]\) and \([e^{-85},30]\), and the propagator series degrees are 190 and 230, respectively. The valley uses $\delta=10^{-6},5\times10^{-7}$. Loop gaps span $10^{-2}$ to $5\times10^{-14}$, with slopes from $10^{-13},5\times10^{-14}$ and refinements at $5\times10^{-7},5\times10^{-14}$ (\path{domain_mass_basis.py} and its integral caches).

Independent band confluence predictions use $24\times3$/$40\times5$ grids, 24/32 inner nodes per segment, intervals $[e^{-80},25]$/$[e^{-90},32]$, and degrees 190/230. Propagator coefficients are generated at 70/85 digits, then sampled and integrated in Float64; the 65-digit projection retains this input accuracy (\path{kinematic_completion_results.json}).

{At the smallest gap in Fig.~\ref{m:fig:3}, \(\delta=5\times10^{-14}\), we repeated the physical integration and the joint fit at 65 digits on the original 55-digit grid. In the order tree, tree plus leading triangle, and tree plus corrected triangle (\(\eta=0.01\) for both loops), the refined minima are
\[
 \sigma_5=3.1807\times10^{-43},\quad 9.6227\times10^{-30},\quad
 9.6021\times10^{-30}.
\]
Raising the arithmetic precision alone changes these values relatively by \(6.22\times10^{-15}\), \(2.47\times10^{-28}\), and \(2.58\times10^{-28}\). At 65 digits, refining the quadrature, endpoints and series order changes them by \(2.42\times10^{-6}\), \(1.87\times10^{-6}\), and \(1.92\times10^{-6}\). This gives five empirical significant digits for each projected minimum, taking \(\lfloor-\log_{10}\epsilon\rfloor\) with \(\epsilon\) the larger relative change. At the smallest plotted gaps in Figs.~\ref{m:fig:1} and~\ref{m:fig:2}, the combined refinements give 13 digits for both isosceles minima (aligned and fixed mismatch) and five for both band minima (aligned and valley).}

\subsection{Numerical checks of the phase determinant and the subleading squeezed terms}\label{s:sec:S1.2}

At \(\alpha=\beta=m=1.5\), the direct calculation gives Table~\ref{s:tab:B1}. In particular, both descendant witnesses are nonzero; either one suffices. Here V is a single soft-branch coefficient, so the coincident diagonal double exchange coefficient is 2V.

\begin{table}[tbp]
\centering\small\setlength{\tabcolsep}{4pt}\renewcommand{\arraystretch}{1.25}
\begin{tabularx}{\textwidth}{@{}p{.16\textwidth}p{.39\textwidth}XX@{}}
\toprule
Quantity & Direct value & \makecell[l]{Relative change\\(arithmetic)} & \makecell[l]{Relative change\\(integration)} \\ \midrule
$\operatorname{Im}(u^*V)$ & $1.77238570678321\times10^{-3}$ & $2.45\times10^{-49}$ & $1.60\times10^{-20}$ \\
$R_{\log}$ & $\begin{gathered}(-1.01864204573314\\+5.52309880909427i)\times10^{-3}\end{gathered}$ & $5.66\times10^{-46}$ & $5.29\times10^{-18}$ \\
$R_0$ & $\begin{gathered}(6.53727613272991\\-12.2709065482494i)\times10^{-3}\end{gathered}$ & $5.15\times10^{-46}$ & $5.00\times10^{-18}$ \\
\bottomrule
\end{tabularx}
\caption{Direct physical nonanalytic coefficients in the conventions of Eq.~\eqref{m:eq:B1}. The moduli of the two residuals are 0.00561624893254866 and 0.0139036371770638.}\label{s:tab:B1}
\end{table}

The first comparison changes only arithmetic from 50 to 80 decimal digits, using 24-point Gauss quadrature on log-y subintervals of width at most two, \(e^{-55}\le y\le25\), and propagator series degree 190. The second holds 80-digit arithmetic fixed, increases the quadrature order to 40, extends the interval to \(e^{-70}\le y\le35\), and increases the series degree to 260. Nodes, weights, function values, and accumulation are all generated at the working precision.

An additional calculation uses the reduction of the moments using the propagator differential equation

\[
\begin{gathered}
V_1=P(s,d)V_0-Q(s,d)u_0,\quad u_1=k(s)u_0,\\
s=3/2+i\alpha,\quad d=\beta^2-\alpha^2.
\end{gathered}
\]

\begin{equation}
\begin{gathered}
P=\frac{(4s-2+d)(6s+d)}{8(2s-1)(s+1)(s+2)},\\
Q=\frac{(s^2+8s+1+d)(s-1)}{16(2s-1)(s+1)^2(s+2)},\\
k=-\frac{s(s+3)(3-s)}{8(2s-1)(s+1)}.
\end{gathered}
\label{s:eq:B6}
\end{equation}

Differentiating these expressions at fixed soft or hard mass supplies a separate evaluation of all descendant partial derivatives. At the refined settings, the direct and reduced \(R_{\log}\) and \(R_0\) differ by \(1.50\times10^{-28}\) and \(3.91\times10^{-28}\) in absolute value. This tests the shifted-moment, source-sign, and symmetric-leg conventions. The hard propagator and its analytic first mass derivative are also compared at \(y=0.3,2\) with \cite{ref8}, Eq. (106), and its mass derivative. Both pointwise relative discrepancies are below \(1.4\times10^{-80}\).

The witnesses exceed their observed integration-refinement changes by more than seventeen orders of magnitude, supporting the sufficient conditions at the tested mean.

\subsection{Loop reduction and derivative checks}\label{s:sec:S1.3}

For the implementation check, the closed signal Eq.~\eqref{m:eq:I4} is compared with the master-integral reduction in Eqs. \(\text{(19)}\), \(\text{(20)}\) and \(\text{(8)}\) of \cite{ref56} at three masses and three soft momenta. The relative differences are below \(9\times10^{-50}\) at 50 digits and \(4\times10^{-79}\) at 80 digits. Analytic mass derivatives agree with direct numerical differentiation at the same precision. Independently evaluating and summing the two hypergeometric branches before taking their folded limit gives relative errors below \(6.5\times10^{-12}\) at \(1-k/E=10^{-12}\); the errors decrease with the limiting parameter. These checks test normalization, phase, derivatives and a cancellation between representations. The finite-gap tree integrals and their refinement in Table~\ref{m:tab:2} test the separate confluence calculation.

For numerical verification, the unfolded Barnes integral is evaluated as the sum of both hypergeometric residue families. At \(1-k/E=10^{-12}\), its relative differences from the endpoint and spatial folded limits are below \(2.3\times10^{-12}\). Algebraic representation checks and the first two mass derivatives agree to better than \(9\times10^{-50}\) at 50 digits and \(1.2\times10^{-79}\) at 80 digits. We also integrate the angular moments along the contour at two complex values of \(S\). The results agree with the integrated form of \eqref{m:eq:J8} to within \(2.1\times10^{-36}\) at 35 digits. These tests check the descendant reduction and its implementation. {We evaluated the external legs directly from the Bunch--Davies modes at \(\mu=1.2,1.5,1.8\). Differentiating the energies of the unequal legs and the spatial momentum before expansion gives the coefficient \(1+d(z)\).} The separate common-projection test is Table~\ref{m:tab:2}.

The common-quotient stability proof in Appendix~\ref{m:sec:E.1} is checked by \path{loop_projection_stability.py}. Symbolic differentiation verifies the physical moving-basis identities, the invertible two-mass compensation, and the rank-three zero-gap amplitude map before imposing the baseline. For a regular even response \(R_0+R_2\chi^2+\cdots\), it gives \(YS/\delta^2\to4m^2R_2/[N(1-t)]\). Using the supplied mass derivatives of the tree shape at \((a,t,h,m)=(1,1/2,0.9,1.5)\), the one-sided limit \(c_{20}\) is 0.0038491 for the leading loop branch and 0.0038409 after its first descendant, with both contacts free. Base-to-refined changes are \(1.87\times10^{-6}\) and \(1.92\times10^{-6}\).

\Needspace{5\baselineskip}
\subsection{Methods for computing the exchange shapes}
The integral representation in Appendix~\ref{m:sec:A} retains the nonanalytic descendants needed for the rank test. Complementary constructions include bootstrap and scalar-seed methods \cite{ref15,ref37,ref43}, Mellin representations \cite{ref34,ref35,ref36}, closed and helical exchange formulas \cite{ref27,ref28}, and spectral gluing \cite{ref38,ref39}. The integration-by-parts and differential-equation methods of Chen and Feng, and Chen, Feng and Tao \cite{ref29,ref30}, underlie automated tree evaluation in MadStree \cite{ref60}; cosmological flow provides an independent evolution approach \cite{ref32,ref33}. Locality, optical-theorem and cutting relations constrain the forward functions \cite{ref41,ref40,ref42}. The present response calculation uses the explicit mixed-propagator integrals and their mass derivatives.


\begin{thebibliography}{99}\small\raggedright\setlength{\itemsep}{3pt plus 1pt minus 1pt}
\bibitem{ref19} J. Maldacena, \emph{JHEP} \textbf{05}: 013 (2003). \href{https://doi.org/10.1088/1126-6708/2003/05/013}{doi:10.1088/1126-6708/2003/05/013}, \href{https://arxiv.org/abs/astro-ph/0210603}{arXiv:astro-ph/0210603}.

\bibitem{ref11} N. Arkani-Hamed and J. Maldacena, ``Cosmological Collider Physics,'' \href{https://arxiv.org/abs/1503.08043}{arXiv:1503.08043} (2015).

\bibitem{ref12} V. Assassi, D. Baumann, and D. Green, \emph{JCAP} \textbf{11}: 047 (2012). \href{https://doi.org/10.1088/1475-7516/2012/11/047}{doi:10.1088/1475-7516/2012/11/047}, \href{https://arxiv.org/abs/1204.4207}{arXiv:1204.4207}.

\bibitem{ref13} H. Lee, D. Baumann, and G. L. Pimentel, \emph{JHEP} \textbf{12}: 040 (2016). \href{https://doi.org/10.1007/JHEP12(2016)040}{doi:10.1007/JHEP12(2016)040}, \href{https://arxiv.org/abs/1607.03735}{arXiv:1607.03735}.

\bibitem{ref10} X. Chen and Y. Wang, \emph{JCAP} \textbf{04}: 027 (2010). \href{https://doi.org/10.1088/1475-7516/2010/04/027}{doi:10.1088/1475-7516/2010/04/027}, \href{https://arxiv.org/abs/0911.3380}{arXiv:0911.3380}.

\bibitem{ref20} X. Chen and Y. Wang, \emph{Phys. Rev. D} \textbf{81}: 063511 (2010). \href{https://doi.org/10.1103/PhysRevD.81.063511}{doi:10.1103/PhysRevD.81.063511}, \href{https://arxiv.org/abs/0909.0496}{arXiv:0909.0496}.

\bibitem{ref14} T. Noumi, M. Yamaguchi, and D. Yokoyama, \emph{JHEP} \textbf{06}: 051 (2013). \href{https://doi.org/10.1007/JHEP06(2013)051}{doi:10.1007/JHEP06(2013)051}, \href{https://arxiv.org/abs/1211.1624}{arXiv:1211.1624}.

\bibitem{ref21} D. Baumann and D. Green, \emph{Phys. Rev. D} \textbf{85}: 103520 (2012). \href{https://doi.org/10.1103/PhysRevD.85.103520}{doi:10.1103/PhysRevD.85.103520}, \href{https://arxiv.org/abs/1109.0292}{arXiv:1109.0292}.

\bibitem{ref23} X. Chen, M. H. Namjoo, and Y. Wang, \emph{JCAP} \textbf{02}: 013 (2016). \href{https://doi.org/10.1088/1475-7516/2016/02/013}{doi:10.1088/1475-7516/2016/02/013}, \href{https://arxiv.org/abs/1509.03930}{arXiv:1509.03930}.

\bibitem{ref24} L. Pinol, S. Aoki, S. Renaux-Petel et al., \emph{Phys. Rev. D} \textbf{107}: L021301 (2023). \href{https://doi.org/10.1103/PhysRevD.107.L021301}{doi:10.1103/PhysRevD.107.L021301}, \href{https://arxiv.org/abs/2112.05710}{arXiv:2112.05710}.

\bibitem{ref25} Z. Qin and Z.-Z. Xianyu, \emph{JHEP} \textbf{10}: 192 (2022). \href{https://doi.org/10.1007/JHEP10(2022)192}{doi:10.1007/JHEP10(2022)192}, \href{https://arxiv.org/abs/2205.01692}{arXiv:2205.01692}.

\bibitem{ref50} E. J. Cand\`es and C. Fernandez-Granda, \emph{Commun. Pure Appl. Math.} \textbf{67}: 906--956 (2014). \href{https://doi.org/10.1002/cpa.21455}{doi:10.1002/cpa.21455}, \href{https://arxiv.org/abs/1203.5871}{arXiv:1203.5871}.

\bibitem{ref6} D. Batenkov, G. Goldman, and Y. Yomdin, \emph{Inf. Inference} \textbf{10}: 515--572 (2021). \href{https://doi.org/10.1093/imaiai/iaaa005}{doi:10.1093/imaiai/iaaa005}.

\bibitem{ref5} D. Batenkov and N. Diab, \emph{Appl. Comput. Harmon. Anal.} \textbf{65}: 181--208 (2023). \href{https://doi.org/10.1016/j.acha.2023.03.002}{doi:10.1016/j.acha.2023.03.002}, \href{https://arxiv.org/abs/2203.11923}{arXiv:2203.11923}.

\bibitem{ref16} Z.-Z. Xianyu and J. Zang, \emph{JHEP} \textbf{03}: 070 (2024). \href{https://doi.org/10.1007/JHEP03(2024)070}{doi:10.1007/JHEP03(2024)070}, \href{https://arxiv.org/abs/2309.10849}{arXiv:2309.10849}.

\bibitem{ref1} S. Aoki, L. Pinol, F. Sano et al., \emph{JHEP} \textbf{09}: 176 (2024). \href{https://doi.org/10.1007/JHEP09(2024)176}{doi:10.1007/JHEP09(2024)176}, \href{https://arxiv.org/abs/2404.09547}{arXiv:2404.09547}.

\bibitem{ref9} S. Aoki and M. Yamaguchi, \emph{JHEP} \textbf{04}: 127 (2021). \href{https://doi.org/10.1007/JHEP04(2021)127}{doi:10.1007/JHEP04(2021)127}, \href{https://arxiv.org/abs/2012.13667}{arXiv:2012.13667}.

\bibitem{ref56} Z. Qin and Z.-Z. Xianyu, ``Cosmological Collider Signals From a Triangle Loop,'' (2026). \href{https://arxiv.org/abs/2609.09288v1}{arXiv:2609.09288v1}.

\bibitem{ref58} A. Herderschee and Q. Lu (with an appendix by M. Borinsky), ``On the Numerical Integration of One-Loop Cosmological Collider Signals,'' (2026). \href{https://arxiv.org/abs/2609.10673v1}{arXiv:2609.10673v1}.

\bibitem{ref44} Planck Collaboration, \emph{Astron. Astrophys.} \textbf{641}: A9 (2020). \href{https://doi.org/10.1051/0004-6361/201935891}{doi:10.1051/0004-6361/201935891}, \href{https://arxiv.org/abs/1905.05697}{arXiv:1905.05697}.

\bibitem{ref45} W. Sohn, D.-G. Wang, J. R. Fergusson et al., \emph{JCAP} \textbf{09}: 016 (2024). \href{https://doi.org/10.1088/1475-7516/2024/09/016}{doi:10.1088/1475-7516/2024/09/016}, \href{https://arxiv.org/abs/2404.07203}{arXiv:2404.07203}.

\bibitem{ref3} P. Suman, D.-G. Wang, W. Sohn et al., ``Searching for Cosmological Collider in the Planck CMB Data II: collider templates and Modal analysis,'' \href{https://arxiv.org/abs/2512.22085}{arXiv:2512.22085} (2025).

\bibitem{ref2} S. Kumar, Q. Lu, Z.-Z. Xianyu et al., ``Scalars at the Cosmological Collider: Full Shapes of Tree Diagrams and Bispectrum Searches using Planck Data,'' \href{https://arxiv.org/abs/2604.07434}{arXiv:2604.07434} (2026).

\bibitem{ref4} O. H. E. Philcox, ``Dissecting the Scalar Cosmological Collider with the Cosmic Microwave Background,'' \href{https://arxiv.org/abs/2607.18369}{arXiv:2607.18369} (2026).

\bibitem{ref46} G. Cabass, O. H. E. Philcox, M. M. Ivanov et al., \emph{Phys. Rev. D} \textbf{111}: 063510 (2025). \href{https://doi.org/10.1103/PhysRevD.111.063510}{doi:10.1103/PhysRevD.111.063510}, \href{https://arxiv.org/abs/2404.01894}{arXiv:2404.01894}.

\bibitem{ref51} G. Cabass, M. M. Ivanov, O. H. E. Philcox et al., \emph{Phys. Rev. Lett.} \textbf{129}: 021301 (2022). \href{https://doi.org/10.1103/PhysRevLett.129.021301}{doi:10.1103/PhysRevLett.129.021301}, \href{https://arxiv.org/abs/2201.07238}{arXiv:2201.07238}.

\bibitem{ref18} S. Weinberg, \emph{Phys. Rev. D} \textbf{72}: 043514 (2005). \href{https://doi.org/10.1103/PhysRevD.72.043514}{doi:10.1103/PhysRevD.72.043514}, \href{https://arxiv.org/abs/hep-th/0506236}{arXiv:hep-th/0506236}.

\bibitem{ref26} X. Chen, Y. Wang, and Z.-Z. Xianyu, \emph{JCAP} \textbf{12}: 006 (2017). \href{https://doi.org/10.1088/1475-7516/2017/12/006}{doi:10.1088/1475-7516/2017/12/006}, \href{https://arxiv.org/abs/1703.10166}{arXiv:1703.10166}.

\bibitem{ref7} C. Cheung, P. Creminelli, A. L. Fitzpatrick et al., \emph{JHEP} \textbf{03}: 014 (2008). \href{https://doi.org/10.1088/1126-6708/2008/03/014}{doi:10.1088/1126-6708/2008/03/014}, \href{https://arxiv.org/abs/0709.0293}{arXiv:0709.0293}.

\bibitem{ref54} T. Colas, Z. Qin, and X. Tong, ``Open Effective Field Theory and the Physics of Cosmological Collider Signals,'' (2025). \href{https://arxiv.org/abs/2512.07941}{arXiv:2512.07941}.

\bibitem{ref55} G. Sun and S. S. C. Wong, ``Tracing out massive fields in cosmology,'' (2026). \href{https://arxiv.org/abs/2609.30370}{arXiv:2609.30370}.

\bibitem{HuenupiLinear} J. Huenupi, C. Mu{\~n}oz, G. A. Palma and S. Sypsas, ``Pushing the Primordial Frontier: Exact Linear Solutions in Multifield Inflation,'' (2026). \href{https://arxiv.org/abs/2606.18248}{arXiv:2606.18248}.

\bibitem{HuenupiStrong} J. Huenupi, C. Mu{\~n}oz, G. A. Palma and S. Sypsas, ``Pushing the Primordial Frontier: Cosmological Collider Signatures at Strong Mixing,'' (2026). \href{https://arxiv.org/abs/2607.14529}{arXiv:2607.14529}.

\bibitem{AhmedHasanMassCorrections} T. Ahmed and S. M. Hasan, ``Massive Triangle in Cosmological Correlator beyond Conformal Coupling,'' (2026). \href{https://arxiv.org/abs/2611.34892}{arXiv:2611.34892}.

\bibitem{AhmedHasanLegendre} T. Ahmed and S. M. Hasan, ``A Legendre Representation of the Massive Cosmological Triangle,'' (2026). \href{https://arxiv.org/abs/2612.00699}{arXiv:2612.00699}.

\bibitem{ref57} Z. Qin and Z.-Z. Xianyu, \emph{JHEP} \textbf{09}: 116 (2023). \href{https://doi.org/10.1007/JHEP09(2023)116}{doi:10.1007/JHEP09(2023)116}, \href{https://arxiv.org/abs/2304.13295}{arXiv:2304.13295}.

\bibitem{ref27} Z. Qin and Z.-Z. Xianyu, \emph{JHEP} \textbf{07}: 001 (2023). \href{https://doi.org/10.1007/JHEP07(2023)001}{doi:10.1007/JHEP07(2023)001}, \href{https://arxiv.org/abs/2301.07047}{arXiv:2301.07047}.

\bibitem{ref49} A. Moradinezhad Dizgah and C. Dvorkin, \emph{JCAP} \textbf{01}: 010 (2018). \href{https://doi.org/10.1088/1475-7516/2018/01/010}{doi:10.1088/1475-7516/2018/01/010}, \href{https://arxiv.org/abs/1708.06473}{arXiv:1708.06473}.

\bibitem{ref48} A. Moradinezhad Dizgah, H. Lee, J. B. Muñoz et al., \emph{JCAP} \textbf{05}: 013 (2018). \href{https://doi.org/10.1088/1475-7516/2018/05/013}{doi:10.1088/1475-7516/2018/05/013}, \href{https://arxiv.org/abs/1801.07265}{arXiv:1801.07265}.

\bibitem{ref47} P. D. Meerburg, M. M\"unchmeyer, J. B. Muñoz et al., \emph{JCAP} \textbf{03}: 050 (2017). \href{https://doi.org/10.1088/1475-7516/2017/03/050}{doi:10.1088/1475-7516/2017/03/050}, \href{https://arxiv.org/abs/1610.06559}{arXiv:1610.06559}.

\bibitem{ref31} J. Chen, B. Feng, Z. Qin et al., ``Loop integrals in de Sitter spacetime: The parity-split IBP system and \(\mathrm d\log\)-form differential equations,'' (2026). \href{https://arxiv.org/abs/2604.14549}{arXiv:2604.14549}.

\bibitem{ref8} Z.-Z. Xianyu and J. Zang, \emph{JHEP} \textbf{03}: 122 (2026). \href{https://doi.org/10.1007/JHEP03(2026)122}{doi:10.1007/JHEP03(2026)122}, \href{https://arxiv.org/abs/2511.08677}{arXiv:2511.08677}.

\bibitem{ref15} N. Arkani-Hamed, D. Baumann, H. Lee et al., \emph{JHEP} \textbf{04}: 105 (2020). \href{https://doi.org/10.1007/JHEP04(2020)105}{doi:10.1007/JHEP04(2020)105}, \href{https://arxiv.org/abs/1811.00024}{arXiv:1811.00024}.

\bibitem{ref37} D. Baumann, D. Green, A. Joyce et al., \emph{SciPost Phys. Community Rep.}: 1 (2024). \href{https://doi.org/10.21468/SciPostPhysCommRep.1}{doi:10.21468/SciPostPhysCommRep.1}, \href{https://arxiv.org/abs/2203.08121}{arXiv:2203.08121}.

\bibitem{ref43} D. Baumann, C. Duaso Pueyo, A. Joyce et al., \emph{JHEP} \textbf{12}: 204 (2020). \href{https://doi.org/10.1007/JHEP12(2020)204}{doi:10.1007/JHEP12(2020)204}, \href{https://arxiv.org/abs/1910.14051}{arXiv:1910.14051}.

\bibitem{ref34} C. Sleight, \emph{JHEP} \textbf{01}: 090 (2020). \href{https://doi.org/10.1007/JHEP01(2020)090}{doi:10.1007/JHEP01(2020)090}, \href{https://arxiv.org/abs/1906.12302}{arXiv:1906.12302}.

\bibitem{ref35} C. Sleight and M. Taronna, \emph{JHEP} \textbf{02}: 098 (2020). \href{https://doi.org/10.1007/JHEP02(2020)098}{doi:10.1007/JHEP02(2020)098}, \href{https://arxiv.org/abs/1907.01143}{arXiv:1907.01143}.

\bibitem{ref36} C. Sleight and M. Taronna, \emph{JHEP} \textbf{12}: 074 (2021). \href{https://doi.org/10.1007/JHEP12(2021)074}{doi:10.1007/JHEP12(2021)074}, \href{https://arxiv.org/abs/2109.02725}{arXiv:2109.02725}.

\bibitem{ref28} Z. Qin and Z.-Z. Xianyu, \emph{JHEP} \textbf{04}: 059 (2023). \href{https://doi.org/10.1007/JHEP04(2023)059}{doi:10.1007/JHEP04(2023)059}, \href{https://arxiv.org/abs/2208.13790}{arXiv:2208.13790}.

\bibitem{ref38} D. Werth, \emph{JHEP} \textbf{12}: 017 (2024). \href{https://doi.org/10.1007/JHEP12(2024)017}{doi:10.1007/JHEP12(2024)017}, \href{https://arxiv.org/abs/2409.02072}{arXiv:2409.02072}.

\bibitem{ref39} J. Gr\"afe and D. Werth, ``All Tree-Level Massive Cosmological Correlators via Spectral Gluing,'' (2026). \href{https://arxiv.org/abs/2607.18223}{arXiv:2607.18223}.

\bibitem{ref29} J. Chen and B. Feng, \emph{JHEP} \textbf{06}: 199 (2024). \href{https://doi.org/10.1007/JHEP06(2024)199}{doi:10.1007/JHEP06(2024)199}, \href{https://arxiv.org/abs/2401.00129}{arXiv:2401.00129}.

\bibitem{ref30} J. Chen, B. Feng, and Y.-X. Tao, \emph{JHEP} \textbf{03}: 075 (2025). \href{https://doi.org/10.1007/JHEP03(2025)075}{doi:10.1007/JHEP03(2025)075}, \href{https://arxiv.org/abs/2411.03088}{arXiv:2411.03088}.

\bibitem{ref60} J. Chen, Y.-X. Tao, X. Wang et al., ``MadStree: automated evaluation of tree-level de Sitter correlators,'' (2026). \href{https://arxiv.org/abs/2610.28526}{arXiv:2610.28526}.

\bibitem{ref32} D. Werth, L. Pinol, and S. Renaux-Petel, \emph{Phys. Rev. Lett.} \textbf{133}: 141002 (2024). \href{https://doi.org/10.1103/PhysRevLett.133.141002}{doi:10.1103/PhysRevLett.133.141002}, \href{https://arxiv.org/abs/2302.00655}{arXiv:2302.00655}.

\bibitem{ref33} L. Pinol, S. Renaux-Petel, and D. Werth, \emph{JCAP} \textbf{02}: 019 (2025). \href{https://doi.org/10.1088/1475-7516/2025/02/019}{doi:10.1088/1475-7516/2025/02/019}, \href{https://arxiv.org/abs/2312.06559}{arXiv:2312.06559}.

\bibitem{ref41} H. Goodhew, S. Jazayeri, and E. Pajer, \emph{JCAP} \textbf{04}: 021 (2021). \href{https://doi.org/10.1088/1475-7516/2021/04/021}{doi:10.1088/1475-7516/2021/04/021}, \href{https://arxiv.org/abs/2009.02898}{arXiv:2009.02898}.

\bibitem{ref40} S. Melville and E. Pajer, \emph{JHEP} \textbf{05}: 249 (2021). \href{https://doi.org/10.1007/JHEP05(2021)249}{doi:10.1007/JHEP05(2021)249}, \href{https://arxiv.org/abs/2103.09832}{arXiv:2103.09832}.

\bibitem{ref42} S. Jazayeri, E. Pajer, and D. Stefanyszyn, \emph{JHEP} \textbf{10}: 065 (2021). \href{https://doi.org/10.1007/JHEP10(2021)065}{doi:10.1007/JHEP10(2021)065}, \href{https://arxiv.org/abs/2103.08649}{arXiv:2103.08649}.

\end{thebibliography}
\end{document}